\documentclass[11pt]{article}
\usepackage[margin=1in]{geometry}
\usepackage[T1]{fontenc}
\usepackage{lmodern}
\usepackage{amsmath,amssymb,amsthm,amsfonts}
\usepackage{graphicx}
\usepackage{xcolor}
\usepackage{bm}
\usepackage{url}
\usepackage[hidelinks]{hyperref}

\newtheorem{theorem}{Theorem}
\newtheorem{proposition}{Proposition}
\newtheorem{lemma}{Lemma}
\newtheorem{corollary}{Corollary}
\newtheorem{assumption}{Assumption}
\theoremstyle{definition}
\newtheorem{definition}{Definition}
\newtheorem{remark}{Remark}

\newcommand{\A}{\mathcal{A}}
\newcommand{\Hb}{H_{\mathrm{b}}}
\newcommand{\Hbar}{\bar{H}}
\newcommand{\Ex}{\mathcal{E}}
\newcommand{\Iinf}{I_{\infty}}
\newcommand{\eqdef}{\triangleq}
\DeclareMathOperator{\I}{I}

\begin{document}

\title{Temporal Information}
\author{%
\begin{tabular}{c@{\hspace{3em}}c}
Wojciech Szpankowski & Ugo Vaccaro\\
\small Department of Computer Science & \small Department of Computer Science\\
\small Purdue University & \small University of Salerno\\
\small West Lafayette, IN 47907, USA & \small 84084 Fisciano (SA), Italy\\
\small \texttt{szpan@purdue.edu} & \small \texttt{uvaccaro@unisa.it}
\end{tabular}}
\date{}

\maketitle

{\renewcommand{\thefootnote}{}\footnotetext{Part of this work has been
submitted to the 2027 IEEE International Symposium on Information Theory
(ISIT).}}

\begin{abstract}
We propose \emph{temporal information} as an information-theoretic
observable for how far into the past a stationary source exerts predictive
influence, motivated by the question of \emph{effective context length} in
large language models (LLMs). For a  regular stationary process $\{X_t\}$ we study
the \emph{gapped} quantity, called temporal information,
$T(d)=H(X_t)-H(X_t\mid X_{-\infty}^{t-d})=\I(X_t;X_{-\infty}^{t-d})$, which
measures the influence of the past beyond a gap of $d$. Temporal information  $T(d)$ \emph{decreases} with $d$: it starts
at $T(1)$ (the predictive information of the whole past)
and decays to $T(\infty)=0$. We characterize the decay of $T(d)$ across source classes: for
finite-order Markov and hidden Markov sources it decays geometrically, at
twice the exponent of the sub-dominant eigenvalue; for $\psi$-mixing sources
it is bounded by the \emph{square} of the mixing coefficient; and under long
memory, $T(d)\sim c\,d^{-\alpha}$.
We give the \emph{effective delay} $d_\epsilon=\min\{d:T(d)\le\epsilon\}$ in closed form
for each class: logarithmic in $1/\epsilon$ for geometric sources and
$\epsilon^{-1/\alpha}$ for long memory. Under finite data of length $n$, the detectable
range grows as $\log n$ (short memory) or $n^{1/\alpha}$ (long memory). We
instantiate $T(d)$ on natural-language text, exhibiting its decay to a
predictable estimation floor, and measure the \emph{full-past} $T(d)$ with a
small autoregressive transformer via a masked-gap estimate, finding it
exceeds the two-point mutual information at short range and its detectable
range obeys the predicted data-scaling. Turning the definition around, a
source of known $T(d)$ serves as a calibrated test signal for sequence
models: the \emph{memory transfer function} $\mathcal H(d)=\widehat T(d)/T(d)$,
the ratio of the model's to the source's temporal information, measures in
bits how much delayed information a model still uses, and on a noisy-echo
source it separates self-attention, a linear state-space model, and an
LSTM.
\end{abstract}


\section{Introduction}

How far back in time does the past influence the present, and how strongly?
The question is old, but it has acquired new urgency. Modern sequence
models such as transformers~\cite{vaswani2017} are advertised by their
\emph{context length}, and a large empirical literature asks whether a token
far in the past still changes the prediction of the next one. The natural source-theoretic object is
the predictive influence of the past \emph{beyond} a given distance, and we
argue it should be named and studied directly. We call it \emph{temporal
information} and define it, deliberately, as a \emph{decaying} function of
distance. For a  regular stationary process $\{X_t\}$ it is defined as
$T(d)=H(X_t)-H(X_t\mid X_{-\infty}^{t-d})=\I(X_t;X_{-\infty}^{t-d})$ for any delay $d\ge1$.

We stress at the outset what $T(d)$ is \emph{not}. It measures how long
information about the past \emph{persists} in the process, not how much
context a predictor \emph{needs}:  a first-order Markov chain can have $T(d)>0$ for
every $d$, yet one symbol of context suffices. The context requirement is the
\emph{residual} information that the far past adds beyond the recent window;
Sec.~\ref{sec:prelim} shows that $T(d)$ equals this residual plus a signed
co-information between window and far past, and the two questions should not be
conflated.

The question has a long history. Shannon~\cite{shannon1951} plotted the
conditional entropy of printed English against context length and read off
where added context ceases to help. Today it is asked of LLMs:
cross-entropy decreases with context length toward a positive
floor~\cite{takahira2016,takahashi2018}, a finite optimal context length can
emerge under finite data~\cite{shi2025}, models use distant context only
coarsely~\cite{khandelwal2018,sun2021,liu2024}, and their effective context
falls short of the nominal one~\cite{hsieh2024,an2024}. These are statements
about a \emph{model}; we ask the prior question about the \emph{source}.

Our proposal organizes the problem around the \emph{gapped} object
$T(d)=\I(X_t;X_{-\infty}^{t-d})$ and its \emph{range}---a characteristic gap by
which $T(d)$ has decayed, i.e., how far influence persists---rather than the
\emph{accumulated-context} object $G(d)=\I(X_t;X_{t-d}^{t-1})$, the information
in the $d$ nearest symbols, and its \emph{horizon}---the window length at which
$G(d)$ saturates, i.e., how much context a predictor needs. The two are duals
---they truncate the past from opposite ends---but only the gapped one decays,
in agreement with the intuition that temporal information should decrease with time.
We make the following contributions.
\begin{enumerate}
\item \textbf{Definitions (Sec.~\ref{sec:prelim}).} We define $T(d)$, note
$T(1)=\Iinf=H(X_t)-\Hbar$ (all the whole past tells about the present symbol;
$\Hbar$ is the entropy rate) and $T(\infty)=0$, and introduce the aggregate
temporal information $\Ex=\sum_d T(d)$ and the mean influence range
$\bar d=\Ex/\Iinf$, justified by a first-moment identity. An exact bridge to
$G(d)$ separates persistence from the context
requirement and gives $\Ex=\Ex_{\mathrm{ex}}+\sum_d\mathcal I(d)$: the excess
entropy (total past--future dependence, with no gap) plus the total
co-information between the recent window and the far past.
\item \textbf{Theory (Sec.~\ref{sec:theory}).} We compute $T(d)$ across
classes: Markov and hidden Markov with geometric decay
$\Theta(|\lambda_2|^{2d})$, where $\lambda_2$ is the sub-dominant eigenvalue; $\psi$-mixing sources, with
$T(d)\le\psi(d-1)^2/\ln2$; long memory $d^{-\alpha}$, with
$\Ex,\bar d<\infty\iff\alpha>1$; the
\emph{effective delay} $d_\epsilon=\min\{d:T(d)\le\epsilon\}$ in closed form for each
class; and the \emph{detectable range}, the largest gap at which $T(d)$ can be
distinguished from zero with $n$ samples ($\log n$ vs.\ $n^{1/\alpha}$).
\item \textbf{Experiments (Sec.~\ref{sec:num}).} We estimate $T(d)$ on text
with the two-point mutual information $\I(X_t;X_{t-d})$ (a single symbol $d$
back)---exhibiting power-law decay to a
predictable plug-in floor---and, via a \emph{masked-gap} transformer
estimate (the $d-1$ hidden symbols are sampled from the model and averaged out),
the full-past $T(d)$ itself, which exceeds the two-point value at
short range; we verify the $\log n$ vs.\ $n^{1/\alpha}$ data-scaling of the
detectable range, where $n$ is the data length.
\item \textbf{Application to architectures (Sec.~\ref{sec:apps}).} Turning
$T(d)$ from a property of a source into an instrument for a model, we define
the \emph{memory transfer function} $\mathcal H(d)=\widehat T(d)/T(d)$, where
$\widehat T(d)\le T(d)$ is the \emph{model} temporal information: the bits
about $X_t$ that a trained model extracts from information $d$ steps old. Thus
$\mathcal H(d)$ is the fraction of the delayed information the model still
uses. We instrument three architectures on a source with closed-form
$T(d)$ and read their signatures against two pathways: a flat single hop for
self-attention and the known $\Theta(\gamma^{2d})$ memory curve of a noisy
contractive relay---the same square law as for Markov and hidden Markov
\emph{sources}.
\end{enumerate}
Several ingredients are classical and are cited as such: the geometric
decay of two-point information in finite Markov chains, the BIC order bound
and its consistency~\cite{csiszar2000}, and the memory curves of linear
networks~\cite{jaeger2001,white2004,ganguli2008}. New are the gapped object
$T(d)$ and its duality with $G(d)$, the matching lower bound for hidden
Markov sources through the projection constant, the square law without
reversibility, the spectral-measure characterization of the decay class,
the detectable range, and the memory transfer function with its calibrated
test source.

\emph{Related work.} Three classical threads bear on $T(d)$, and it should be
separated from each. \emph{Accumulated context.} The convergence of the
windowed conditional entropy to $\Hbar$, and the area between them, were
organized into excess entropy / effective measure
complexity~\cite{grassberger1986,crutchfield2003} and predictive
information~\cite{bialek2001}; the excess entropy
$\I(X_{-\infty}^{t-1};X_{t}^{\infty})$ measures the whole past--future
dependence with \emph{no} gap. The block mutual information
$\I(X_1^{L};X_{L+1}^{2L})$ grows sub-extensively in language (Hilberg's
law~\cite{hilberg1990,debowski2021}) and underlies recent long-context
analyses of sequence models~\cite{chen2025}. For sources with hidden state
the entropy rate has no closed form (a Blackwell-measure
integral~\cite{blackwell1957,birch1962}) and is studied by analytic
information theory~\cite{jacquet2008,drmota2023}.
\emph{Two-point decay.} The two-point mutual information $\I(X_t;X_{t-d})$ is
the classical time-delayed mutual information used to select embedding
delays~\cite{fraser1986}; for language it decays as a power
law~\cite{li1990,ebeling1994,lin2017}, a hallmark of hierarchical latent
structure. It equals $T(d)$ for a source of Markov order at most one.
\emph{Mixing.} The gap-indexed decay of past--future information is
quantified by the mixing coefficients of ergodic theory~\cite{bradley2005};
in particular the \emph{information regularity} coefficient
$\I(X_{-\infty}^{0};X_{d}^{\infty})$ of Kolmogorov, Rozanov, and
Pinsker~\cite{kolmogorov1960,pinsker1964,ibragimov1978} is the past--future
analog of $T(d)$, of which $T(d)$ is the single-symbol restriction---the part
a next-symbol predictor sees. On the learning side, Sharan et
al.~\cite{sharan2018} bound the window a predictor needs by the past--future
mutual information, a statement about the residual information rather than
about $T(d)$. Our $T(d)$ occupies a remaining cell---a single present symbol
against the \emph{entire remaining past beyond} a gap $d$. What is new here
is not the algebra but the object and its use: to our knowledge the gapped
$T(d)$ has not been isolated as a measure of \emph{temporal information},
characterized across source classes by its decay rate, effective delay, and
detectable range, nor used to separate memory persistence from the
context requirement in the \emph{effective context length} question for
LLMs~\cite{shi2025}, which motivates it here.

\section{Preliminaries and Definitions}
\label{sec:prelim}

Let $\{X_t\}_{t\in\mathbb Z}$ be a stationary, ergodic process on a finite
alphabet $\A$ with $|\A|=K$. Write
$X_i^j=(X_i,\dots,X_j)$ and $X_{-\infty}^{\,j}=(\dots,X_{j-1},X_j)$; all
entropies are in bits and $\Hb(\cdot)$ is the binary entropy. We assume the
process is \emph{regular} (Kolmogorov): the remote-past tail field
$\mathcal T_\infty=\bigcap_{d\ge1}\sigma(X_{-\infty}^{\,t-d})$ is trivial, so that
sufficiently distant symbols carry no information about the present.
Regularity is implied by strong mixing and holds for every source class
discussed below.

\begin{definition}[Temporal information and accumulated-context functional]
For $d\ge1$, the \emph{temporal
information} at gap $d$ is
\begin{equation}
\label{eq-Td}
T(d)\eqdef H(X_t)-H\!\left(X_t\mid X_{-\infty}^{\,t-d}\right)=\I\!\left(X_t;X_{-\infty}^{\,t-d}\right)
\end{equation}
and, for $d\ge0$, the \emph{accumulated-context functional} $G(d)$ is
\begin{equation}
G(d)\eqdef\I(X_t;X_{t-d}^{t-1})=H(X_t)-H(X_t\mid X_{t-d}^{t-1}),
\label{eq:Gdef}
\end{equation}
with $G(0)=0$ (empty window).
\end{definition}

Thus $T(d)$ conditions on the entire past up to $d$ steps back, leaving a
gap of $d-1$ symbols between the conditioning set and $X_t$; it measures how
much the process at distance $\ge d$ still tells us about the present, hence how information decays with time $d$. The
index $d$ is the \emph{gap}; a \emph{range}, defined below, is a
characteristic value of $d$ extracted from $T(\cdot)$.

\begin{proposition}[Monotone decay]
\label{prop:decay}
$T(d)$ is non-increasing and 
\[
T(1)=\Iinf\eqdef H(X_t)-\Hbar=\I(X_t;X_{-\infty}^{t-1}),
\qquad T(\infty)=0,
\]
where $\Hbar$ is the entropy rate. Also, 
$\Delta(d)\eqdef T(d)-T(d+1)=\I(X_t;X_{t-d}\mid X_{-\infty}^{\,t-d-1})\ge0$
satisfy $\sum_{d\ge1}\Delta(d)=\Iinf$. Moreover $T(1)=\Iinf>0$ \emph{unless}
$\{X_t\}$ is i.i.d.\ (equivalently $H(X_t)=\Hbar$), in which case
$T(d)\equiv0$;  thus $T(1)>0$ if and only if the source is not i.i.d.,
although $T(d)$ may vanish at larger gaps.
\end{proposition}
\begin{proof}
Enlarging the conditioning set from $X_{-\infty}^{t-d-1}$ to
$X_{-\infty}^{t-d}$ cannot decrease mutual information, so $T$ is
non-increasing; $T(1)=H(X_t)-H(X_t\mid X_{-\infty}^{t-1})=H(X_t)-\Hbar$ by
definition of the entropy rate, and $T(\infty)=\lim_d\I(X_t;X_{-\infty}^{t-d})=\I(X_t;\mathcal T_\infty)=0$
by regularity (the limit holds by backward martingale convergence of
$P(X_t{=}x\mid X_{-\infty}^{t-d})$, $X_t$ being finite-valued). The decrement is a chain-rule term, and the telescoping sum is
$T(1)-T(\infty)=\Iinf$. For strict positivity, $\Iinf=\I(X_t;X_{-\infty}^{t-1})=0$
iff $X_t\perp X_{-\infty}^{t-1}$; by stationarity this independence propagates to
every finite block, $P(X_1^n)=\prod_i P(X_i)$, so the process is i.i.d., and
conversely an i.i.d.\ source has $\Hbar=H(X_t)$ and hence $\Iinf=0$ (and, by
monotonicity, $T(d)\equiv0$).
\end{proof}

The clash with the accumulated-context functional
$\I(X_t;X_{t-d}^{t-1})$, which \emph{increases} to $\Iinf$, is resolved
by noting that the two truncate the past from opposite ends. Writing
$T_k(d)\eqdef\I(X_t;X_{t-d-k+1}^{\,t-d})$ for the block of $k$ symbols
ending $d$ back, the accumulated functional is exactly $G(k)=T_k(1)$ (grow the block, no gap),
while $T(d)=\lim_{k\to\infty}T_k(d)$. Thus $G$ increases from
$G(0)=0$ to $G(\infty)=\Iinf$, while $T$ decreases from $T(1)=\Iinf$ to
$T(\infty)=0$. Fig.~\ref{fig:classes}(c) shows both for three sources: $G$
typically saturates within a few symbols, while $T$ may persist for many.

Now we will introduce some related quantities and discuss their properties.

\begin{lemma}[First-moment identity]
\label{lem:moment}
Let $\mathcal E=\sum_{d\ge1}T(d)$. Then
\begin{equation}
\mathcal E=\sum_{d\ge1}d\,\Delta(d),
\qquad
I_\infty=\sum_{d\ge1}\Delta(d),
\end{equation}
where the first equality holds in $[0,\infty]$.
If $I_\infty>0$, then
$\{\Delta(d)/I_\infty\}_{d\ge1}$ is a probability mass
function on the positive integers, the influence-range
distribution, with possibly infinite mean
$\bar d=\mathcal E/I_\infty$.
\end{lemma}
\begin{proof}
By Proposition~\ref{prop:decay}, $\Delta(d)\ge0$ and $T(d)\to0$.
Telescoping therefore gives
\[
T(d)=\sum_{j\ge d}\Delta(j).
\]
Since all summands are nonnegative, Tonelli's theorem yields
\[
\mathcal E
=\sum_{d\ge1}\sum_{j\ge d}\Delta(j)
=\sum_{j\ge1}\sum_{d=1}^{j}\Delta(j)
=\sum_{j\ge1}j\,\Delta(j),
\]
including when these sums are infinite.
Taking $d=1$ in the telescoping identity gives
$\sum_{j\ge1}\Delta(j)=T(1)=I_\infty$.
For $I_\infty>0$, normalization and the asserted mean
follow by division by $I_\infty$.
\end{proof}

A \emph{range} is a characteristic distance in the gap $d$ over which the
past retains predictive influence---the temporal-information analog of a
correlation length. Because $T(d)$ is an entire decay curve, ``how far''
influence reaches is not a single number; several inequivalent scalars
summarize it, and we keep three terminologically distinct.

\begin{definition}[Range summaries]
\label{def:ranges}
For a decaying $T(d)$:
\begin{itemize}
\item the \emph{mean range} $\bar d\eqdef\Ex/\Iinf$, the expectation of $d$
under the influence-range distribution $\{\Delta(d)/\Iinf\}$ of
Lemma~\ref{lem:moment}---the average lag at which predictive information
sits;
\item the \emph{effective delay} (or $\epsilon$-delay)
$d_\epsilon\eqdef\min\{d:T(d)\le\epsilon\}$, the gap beyond which $T$ has
fallen below tolerance $\epsilon$---a quantile of the same curve;
\item the \emph{detectable range} $d_{\max}(n)$
(Thm.~\ref{thm:detect}), the largest gap statistically distinguishable from
zero at sample size $n$.
\end{itemize}
The first two are properties of the \emph{source}; the third is a property
of the \emph{estimator} under finite data.
\end{definition}

\emph{Matched-range relation.} Since both $T$ and $G$ are $H(X_t)$ minus a
conditional entropy, at the same $d$ they differ only by those two
conditional entropies:
\begin{equation}
T(d)-G(d)=H(X_t\mid X_{t-d}^{t-1})-H(X_t\mid X_{-\infty}^{t-d}),
\label{eq:TG}
\end{equation}
i.e.\ the \emph{windowed} conditional entropy (given the $d$ nearest
symbols) minus the \emph{gapped} one (given the entire past beyond $d$).
$G(d)$ tends to $\Iinf$ as $d\to\infty$, while
$T(1)=\Iinf$. For $\Iinf>0$, $T-G$ is non-increasing
from $\Iinf-G(1)\ge0$ to $-\Iinf<0$. Hence
$T(d)\ge G(d)$ on an initial finite interval of integer
gaps, and $T(d)<G(d)$ thereafter. Equality need not occur
at an integer gap; if it does, it need not be unique.

\emph{Exact partition.} How much of $T(d)$ does a predictor that sees the
$d-1$ most recent symbols actually need? Split the past into the gap
$W=X_{t-d+1}^{t-1}$ (lags $1,\dots,d-1$) and the far past
$R=X_{-\infty}^{t-d}$ (lags $\ge d$), so that $\I(X_t;W,R)=\Iinf$. Revealing
first $W$ and then $R$, the chain rule gives
\begin{equation}
\Iinf=\I(X_t;W)+\I(X_t;R\mid W)=G(d-1)+T^{\mathrm{res}}(d),
\label{eq:chain}
\end{equation}
where the \emph{residual information}
$T^{\mathrm{res}}(d)\eqdef\I(X_t;R\mid W)=\Iinf-G(d-1)\ge0$ is what the far
past adds once the gap is known: a predictor with context $d-1$ loses
exactly $T^{\mathrm{res}}(d)$ bits per symbol. By contrast,
$T(d)=\I(X_t;R)$ is what the far past tells when the gap is \emph{not}
known. The two differ by
\[
\mathcal I(d)\eqdef T(d)-T^{\mathrm{res}}(d)=\I(X_t;R)-\I(X_t;R\mid W),
\]
the part of the far past's information about $X_t$ that the gap
duplicates (the co-information of $X_t$, $W$, $R$; sign conventions for
co-information vary, and ours is this one). Thus
\begin{equation}
T(d)=T^{\mathrm{res}}(d)+\mathcal I(d),
\label{eq:resid}
\end{equation}
and, substituting \eqref{eq:chain},
\begin{equation}
G(d-1)+T(d)=\Iinf+\mathcal I(d).
\label{eq:bridge}
\end{equation}
$\mathcal I(d)>0$ means \emph{redundancy}: the gap repeats what the far
past knows. $\mathcal I(d)<0$ means \emph{synergy}: the far past is
informative only together with the gap.

The naive complementarity $T(d)=\Iinf-G(d-1)$ holds iff
$\mathcal I(d)=0$. It is \emph{not} implied by finite order:
for a source of Markov order $\le d-1$ the window is sufficient,
$T^{\mathrm{res}}(d)=0$, and $T(d)=\mathcal I(d)\ge0$.
The far past may still be informative, but any such information
is entirely redundant given the window. It is also possible that
$T(d)=0$. This is the precise sense in which $T(d)$ measures
\emph{persistence} while $T^{\mathrm{res}}(d)$ measures the
\emph{context requirement}: a predictor with window $d-1$ loses
exactly $T^{\mathrm{res}}(d)$ bits per symbol, however large
$T(d)$ is.

\emph{Example (persistence vs.\ context requirement).}
Fix $D\ge1$ and $0<q<1/2$. Let $(Z_t)$ be the stationary binary process
$Z_t=Z_{t-D}\oplus N_t$ with $N_t$ i.i.d.\ $\mathrm{Bernoulli}(q)$ and
uniform i.i.d.\ seeds, so that $Z_t$ is uniform and $Z_t$ depends on the
past of $Z$ only through $Z_{t-D}$. Let $(U_t)$ be i.i.d.\ fair bits,
independent of $(Z_t)$, and set
\[
X_t=(U_t,\;U_{t-1}\oplus Z_t),\qquad J\eqdef1-\Hb(q).
\]
The full past $X_{-\infty}^{t-1}$ reveals $U_{t-1}$ (from $X_{t-1}$) and
$Z_{t-D}$ (from $X_{t-D}$ and $X_{t-D-1}$), so $T(1)=\Iinf=J$. The past
through $t-2$ misses the fair bit $U_{t-1}$, which masks $Z_t$, so
$T(d)=0$ for every $d\ge2$. Yet a window of the $L\le D$ most recent symbols
does not reveal $Z_{t-D}$, while $L=D+1$ does: $G(L)=0$ for $L\le D$ and
$G(L)=J$ for $L\ge D+1$. Hence $T^{\mathrm{res}}(d)=J$ for $d\le D+1$, and
the minimal Markov order is $D+1$. The temporal-information curve is the
same for every $D$, while the required context grows without bound.

\emph{Increment view.} The increments
$g_d\eqdef G(d)-G(d-1)=\I(X_t;X_{t-d}\mid X_{t-d+1}^{t-1})$ and
$\Delta(d)=T(d)-T(d+1)=\I(X_t;X_{t-d}\mid X_{-\infty}^{t-d-1})$ both measure
the lag-$d$ symbol $X_{t-d}$, conditioned respectively on the \emph{nearer}
and on the \emph{older} side; $G$ and $T$ are the partial sums of the same
chain-rule decomposition of $\Iinf$, accumulated from opposite ends. 

\emph{Relation to excess entropy.} The excess entropy is
$\Ex_{\mathrm{ex}}=\sum_{L\ge1}\bigl(H(X_t\mid X_{t-L+1}^{t-1})-\Hbar\bigr)
=\sum_{d\ge1}T^{\mathrm{res}}(d)$~\cite{crutchfield2003}. Summing
\eqref{eq:resid} over $d$ gives, whenever $\Ex_{\mathrm{ex}}$ and $\Ex$ are
finite,
\begin{equation}
\Ex=\Ex_{\mathrm{ex}}+\sum_{d\ge1}\mathcal I(d):
\label{eq:EexI}
\end{equation}
aggregate temporal information is excess entropy plus the total
co-information between window and far past. By the argument of
Lemma~\ref{lem:moment}, $\Ex_{\mathrm{ex}}=\sum_{d\ge1}d\,g_d$ with the
increments $g_d$ above: the excess entropy is the first moment of the
near-conditioned increments, as $\Ex$ is of the far-conditioned ones.

\section{Theoretical Results}
\label{sec:theory}

\begin{figure}[t]
\centering
\includegraphics[width=\textwidth]{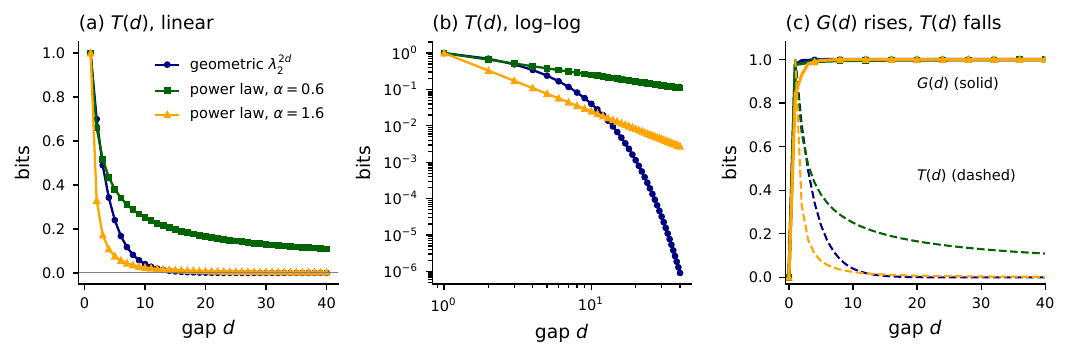}
\caption{Universality classes of temporal information, with $T(1)=\Iinf=1$
bit. (a) Linear scale: Markov and hidden Markov sources decay geometrically
($\propto|\lambda_2|^{2d}$, here $|\lambda_2|^2=0.7$); long-memory sources
decay as $d^{-\alpha}$ ($\alpha=0.6$, $1.6$). (b) Log--log scale: geometric
curves bend down, power laws are straight. The aggregate $\Ex=\sum_dT(d)$
and the mean range $\bar d=\Ex/\Iinf$ are finite for geometric decay and for
$\alpha>1$, infinite for $\alpha\le1$. (c) The accumulated context $G(d)$
(solid) against $T(d)$ (dashed) for the same three curves: $G$ rises from
$0$ to $\Iinf$, $T$ falls from $\Iinf$ to $0$. Since $T(d)$ does not
determine $G(d)$, panel (c) uses, for each $T(d)$, the stationary Gaussian
source with exactly that $T(d)$ and nonnegative innovation (Wold)
coefficients, for which $G(d)$ is computed exactly. In all three $G$
reaches $\Iinf$ within $1$--$3$ symbols while $T(d)$ persists: the far past
keeps information that the recent window already contains
($T^{\mathrm{res}}\ll T$, Sec.~\ref{sec:prelim}).}
\label{fig:classes}
\end{figure}

Let $1=\lambda_1>|\lambda_2|\ge\cdots$ denote the eigenvalues of the
relevant stochastic kernel. Fig.~\ref{fig:classes} shows the two decay
regimes. Matching lower bounds need a non-degeneracy condition.

\begin{assumption}[Spectral non-degeneracy]
\label{ass:spec}
The sub-dominant eigenvalue $\lambda_2$ satisfies
$0<|\lambda_2|<1$, is real and simple, and
$|\lambda_3|<|\lambda_2|$. 
The observation map ($X_t$ as a coordinate of the state
$S_t$, or $X_t=f(S_t)$) has nonzero projected vectors
$u$ and $v$, as defined in Appendix~\ref{app:gapped}.

\end{assumption}
Without it the upper bounds below still hold, but the observed process may
cancel the leading mode.

\subsection{Finite memory: i.i.d.\ and Markov of order $r$}

We start with a Markov process of order $r\ge 0$ and estimate the temporal information $T(d)$ and the effective delay $d_{\epsilon}$.

\begin{proposition}[Markov decay and the binary closed form]
\label{prop:markov}
For an i.i.d.\ source $T(d)\equiv0$ (so $d_\epsilon=1$). For a Markov chain of order $r$,
$T(d)=\I(X_t;S_{t-d})$ where $S_u=X_{u-r+1}^{u}$ is the state,
$T(d)=O\bigl(d^{2(m-1)}|\lambda_2|^{2d}\bigr)$ with $m$ the largest Jordan
block of the state chain at modulus $|\lambda_2|$, and
$T(d)=\Theta(|\lambda_2|^{2d})$ under Assumption~\ref{ass:spec}. 
For the symmetric binary chain of order~1 with
stay-probability $a$ ($\lambda_2=2a-1$, $0<|\lambda_2|<1$),
\begin{equation}
T(d)=1-\Hb\!\left(\frac{1-\lambda_2^{\,d}}{2}\right)
\;\sim\;\frac{\lambda_2^{2d}}{2\ln2},
\label{eq:binary}
\end{equation}
and the effective delay is
$d_\epsilon\approx\dfrac{\ln(1/\epsilon)}{2\ln(1/|\lambda_2|)}$.
\end{proposition}
\begin{proof}
By the Markov property $X_t\perp X_{-\infty}^{t-d-1}\mid S_{t-d}$, so
$T(d)=\I(X_t;S_{t-d})$; through the chain
$X_t - S_{t-1}-\cdots-S_{t-d}$ this is $O(|\lambda_2|^{2d})$ up to the
Jordan factor, with a matching lower bound under Assumption~\ref{ass:spec}
(Appendices~\ref{app:gapped} and~\ref{app:nonrev}). For $r=1$ the state is
$X_{t-d}$. In the symmetric binary chain each step keeps the symbol with
probability $a$ and flips it with probability $f=1-a$, independently, so
$X_t\ne X_{t-d}$ iff an odd number of the $d$ steps flip. That probability is
$\tfrac12\bigl(1-(1-2f)^d\bigr)=\tfrac12(1-\lambda_2^d)$, since $1-2f=2a-1=
\lambda_2$ (equivalently,
$P^d=\tfrac12\bigl[\begin{smallmatrix}1+\lambda_2^d&1-\lambda_2^d\\
1-\lambda_2^d&1+\lambda_2^d\end{smallmatrix}\bigr]$). Hence
$X_t\mid X_{t-d}$ is a binary symmetric channel with crossover
$(1-\lambda_2^{d})/2$ and uniform input, and
$T(d)=\I(X_t;X_{t-d})=1-\Hb\bigl((1-\lambda_2^d)/2\bigr)$. Expanding $\Hb(\tfrac12-\delta)=1-\tfrac{2}{\ln2}\delta^2
+O(\delta^4)$ yields~\eqref{eq:binary}.
\end{proof}

\emph{Can memory die at a finite gap?} For a first-order chain
$T(d)=\I(X_t;X_{t-d})$, and the next result says that it vanishes at a
finite gap only in a degenerate case.

\begin{proposition}[Strict positivity for first-order chains.]
\label{prop:strict-pos}%
Let $\{X_t\}$ be a stationary irreducible aperiodic first-order
Markov chain on at least two states, with transition matrix $P$
and stationary row vector $\pi$. Then $T(d)>0$ for every
$d\ge1$ if and only if $|\lambda_2|>0$. In particular,
nonsingularity of $P$ is sufficient.
\end{proposition}
\begin{proof}
Let $\mathbf 1$ be the column vector of ones and put
$\Pi=\mathbf 1\pi$. The Markov property gives
$T(d)=\I(X_t;X_{t-d})$. Since $\pi_i>0$ for every state,
independence of $X_t$ and $X_{t-d}$ is equivalent to
$P^d(i,j)=\pi_j$ for every $i,j$. Hence
\[
T(d)=0 \quad\Longleftrightarrow\quad P^d=\Pi.
\]
If $Pv=\lambda v$ with $\lambda\ne0,1$, then
$\pi v=\pi Pv=\lambda\pi v$, so $\pi v=0$. Therefore
$P^dv=\lambda^dv\ne0$, whereas $\Pi v=0$.
Thus $P^d\ne\Pi$ for every $d\ge1$.

Conversely, if all eigenvalues of $P$ other than $1$ are zero,
all eigenvalues of $Q=P-\Pi$ are zero. By the
Cayley--Hamilton theorem, $Q$ is nilpotent. Since
$P\Pi=\Pi P=\Pi$ and $\Pi^2=\Pi$, we have
$Q^d=P^d-\Pi$ for every $d\ge1$. Thus $P^d=\Pi$ for all
sufficiently large $d$, and $T(d)=0$ at those gaps.
\end{proof}
\emph{Meaning.} Generically, memory of a first-order chain never dies
exactly; it only decays. The degenerate case does occur: for i.i.d.\ fair
bits $U_t$, the chain $X_t=(U_t,U_{t-1})$ on four states has $T(1)>0$ but
$T(d)=0$ for $d\ge2$, and all eigenvalues of its kernel other than $1$ are
zero.
\subsection{Markov of unknown order}
\label{sec:unknown}

\emph{The question.} If the source is Markov of unknown order $r$, how large
an order can be identified from $n$ samples? We show that the answer is at
most about $\log_K n$, for every sample and every source. This cap comes from
the size of the model class, not from $T(d)$, and must be kept apart from the
detectable range of Sec.~\ref{sec:detect}.

\emph{Order through $G$.} For minimal order $r\ge1$, $r$ is the largest lag at
which the windowed increment $g_d=G(d)-G(d-1)$ of Sec.~\ref{sec:prelim} is
nonzero: $g_r>0$ and $g_d=0$ for $d>r$. Thus $G(d)=\Iinf$ for all $d\ge r$:
the accumulated functional saturates at the order, even though $T(d)$ keeps
decaying. Estimating $r$ is therefore a model-selection problem.

\emph{The cost of an order.} Let $\kappa_\tau=(K-1)K^\tau$ be the number of free
parameters of the order-$\tau$ Markov class and
$\delta_\tau\eqdef H(X_t\mid X_{t-\tau}^{t-1})-\Hbar=\Iinf-G(\tau)
=T^{\mathrm{res}}(\tau+1)\ge0$, the residual information of
Sec.~\ref{sec:prelim}, which vanishes iff $\tau\ge r$. The order-$\tau$ normalized maximum-likelihood code
$P^{(\tau)}_{\mathrm{NML}}$ has expected redundancy
\begin{equation}
\mathbb E\bigl[-\log P^{(\tau)}_{\mathrm{NML}}(X_1^n)\bigr]-n\Hbar
=\underbrace{n\,\delta_\tau}_{\text{approx.}}
+\underbrace{R^*_n(\tau)}_{\text{estimation}}+O(1),
\label{eq:regret}
\end{equation}
where
\[
R^*_n(\tau)=\frac{\kappa_\tau}{2}\log\frac{n}{2\pi}
+\log\!\int\!\sqrt{\det I(\theta)}\,d\theta+o(1)
\]
is the NML (Shtarkov) regret of the order-$\tau$ class,
for fixed $\tau$~\cite{shtarkov1987,rissanen1984,drmota2004,drmota2023}.
A short context costs $n\delta_\tau$, linear in $n$; a long one costs a
regret growing like $K^\tau\log n$. Order selection balances the two.

\emph{BIC.} The Bayesian information criterion~\cite{schwarz1978} keeps only
the leading term of the regret. Let
\[
\mathrm{ML}_\tau(X_1^n)\eqdef\max_q\prod_{i=\tau+1}^{n}q(X_i\mid X_{i-\tau}^{i-1})
\]
be the maximized likelihood of the order-$\tau$ class (one law $q(\cdot\mid w)$
on $\A$ per context $w\in\A^\tau$; empty context for $\tau=0$), and let the
BIC order be the smallest minimizer
\[
\widehat r(n)\eqdef\min\arg\min_{0\le\tau<n}
\Bigl\{-\log\mathrm{ML}_\tau(X_1^n)+\tfrac{\kappa_\tau}{2}\log n\Bigr\}.
\]

\emph{$T(d)$ for an order-$r$ source.} Once the order is known, $T(d)$ has
a closed form. Let $S_u=X_{u-r+1}^{u}\in\A^r$ be the state, $P$ its kernel,
$\pi$ its stationary law, and $\lambda_2(r)$ the sub-dominant eigenvalue of
$P$ with largest Jordan block $m_r$. Write
$P^{d}(s,x)\eqdef\sum_{s':\,s'_r=x}(P^{d})_{ss'}$ for the probability that the
symbol $d$ steps after state $s$ equals $x$, $p(x)=\sum_s\pi(s)P^d(s,x)$ for
the marginal of $X_t$, and
\[
\psi_r(d)\eqdef\max_{s\in\A^r,\,x\in\A}\Bigl|\frac{P^{d}(s,x)}{p(x)}-1\Bigr|,
\]
the analog of the mixing coefficient of Sec.~\ref{sec:mixing}. The plug-in
estimate $\widehat T_n(d)$ evaluates \eqref{eq:Tplugin} below at
$r=\widehat r(n)$, with $P$ replaced by the maximum-likelihood kernel
$\widehat P_n$ and $\pi$ by its stationary law.

Part~(i) below is a direct consequence of the BIC penalty and, with the
consistency theorem of Csisz\'ar and Shields, essentially
known (cf.~\cite{csiszar2000,finesso1990}); part~(ii) gives $T(d)$.

\begin{proposition}[Unknown order]
\label{prop:order}
\begin{enumerate}
\item[(i)] For $K,n\ge2$ and every sample $X_1^n$,
$\widehat r(n)\le\tau_{\max}(n)$, where
\begin{align*}
\tau_{\max}(n)&\eqdef\log_K\Bigl(1+\frac{2n\log K}{(K-1)\log n}\Bigr)\\
&=\log_K\frac{n}{\log n}+O(1).
\end{align*}
\item[(ii)] If the source is stationary, irreducible and aperiodic Markov of
minimal order $r$, then $\widehat r(n)=r$ eventually,
almost surely~\cite{csiszar2000}, and for every $d\ge1$
\begin{equation}
\begin{split}
T(d)&=\sum_{s\in\A^r}\pi(s)\sum_{x\in\A}P^{d}(s,x)\log\frac{P^{d}(s,x)}{p(x)}\\
&\le\frac{\psi_r(d)^2}{\ln2},
\end{split}
\label{eq:Tplugin}
\end{equation}
with $\psi_r(d)=O\bigl(d^{m_r-1}|\lambda_2^{d}(r)|\bigr)$, so
$T(d)=O\bigl(d^{2(m_r-1)}|\lambda_2^{2d}(r)|\bigr)$. Moreover
$\widehat T_n(d)\to T(d)$ almost surely for every fixed $d$.
\end{enumerate}
\end{proposition}
\begin{proof}
(i) Order $0$ is a candidate, so
$\tfrac{\kappa_{\widehat r}-\kappa_0}{2}\log n\le\log\mathrm{ML}_{\widehat r}-\log\mathrm{ML}_0\le n\log K$,
since $\mathrm{ML}_{\widehat r}\le1$ and $\mathrm{ML}_0\ge K^{-n}$ (uniform
i.i.d.\ law). Substitute $\kappa_{\widehat r}-\kappa_0=(K-1)(K^{\widehat r}-1)$.
(ii) The equality is $T(d)=\I(X_t;S_{t-d})$ (Prop.~\ref{prop:markov}).
It averages $D_{\mathrm{KL}}(P^d(s,\cdot)\,\|\,p)$ over $s\sim\pi$, and,
as in Thm.~\ref{thm:mixing}, $D_{\mathrm{KL}}\le\ln(1+\chi^2)\le\chi^2$ nats
with $\chi^2=\sum_xp(x)(P^d(s,x)/p(x)-1)^2\le\psi_r(d)^2$. The rate follows
from $P^d-\mathbf1\pi=O(d^{m_r-1}|\lambda_2^{d}(r)|)$ (App.~\ref{app:nonrev}).
For fixed order, $\widehat P_n\to P$ a.s.\ by the ergodic theorem, and
\eqref{eq:Tplugin} is continuous in $P$ for fixed $d$.
\end{proof}

\emph{Meaning.} Three points matter for temporal information.

\emph{(a) Two finite-data limits.} The resolvable order is
$\Theta(\log_K n)$, set by the alphabet; the detectable gap of
Thm.~\ref{thm:detect} is $\Theta(\log_{1/\rho}n)$ for geometric decay, set by
the spectral gap. Beyond the detectable gap a plug-in estimate of mutual
information saturates at its floor $\epsilon_n$.

\emph{(b) What order selection estimates.} Since
$\delta_\tau=T^{\mathrm{res}}(\tau+1)$, BIC locates where $G$ saturates---the
context requirement---not the persistence $T(d)$: for $d>r$, $T(d)>0$ is
entirely co-information $\mathcal I(d)$ in \eqref{eq:resid}, invisible to and
unneeded by any order selector.

\emph{(c) What the order does to $T(d)$.} By \eqref{eq:Tplugin} the order
enters the decay of $T(d)$ only through $\lambda_2(r)$, but decisively. The
plug-in $\widehat T_n(d)$ extrapolates the fitted chain to every gap $d$ and
is not limited by $\epsilon_n$; with a wrong order $\tau\ne r$ it uses the
wrong state chain, hence the wrong $\lambda_2(\tau)$ and the wrong decay
rate. The extrapolation therefore requires $r\le\tau_{\max}(n)$.

\subsection{Mixing processes and long memory}
\label{sec:mixing}
 
Let us recall that a process is $\psi$-mixing if there exists a bounded
function $\psi(g)$ with $\psi(g)\to0$ such that for all $g\ge1$ and any two
events $A$ and $B$ separated by $g$ symbols
\begin{equation}
(1-\psi(g))\,P\{A\}P\{B\}\le P\{AB\}\le(1+\psi(g))\,P\{A\}P\{B\},
\label{eq:psimix}
\end{equation}
equivalently $\bigl|P\{AB\}/(P\{A\}P\{B\})-1\bigr|\le\psi(g)$. Since
$\psi$-mixing implies $\phi$-, $\beta$- and strong ($\alpha$-)mixing~\cite{bradley2005},
it is the strongest of the classical mixing conditions and the natural one for controlling
$\I(X_t;X_{-\infty}^{t-d})$.

\begin{theorem}[Mixing bound and long memory]
\label{thm:mixing}
\begin{enumerate}
\item[(i)] If the source is $\psi$-mixing, then for $d\ge2$
\[
T(d)\le\log_2\!\bigl(1+\psi(d-1)^2\bigr)\le\frac{\psi(d-1)^2}{\ln2}.
\]
In particular, if $\psi(g)\le C\rho^{g}$ with $\rho\in(0,1)$, then
$T(d)=O(\rho^{2d})$, $\Ex<\infty$, and
$d_\epsilon\le\dfrac{\ln(1/\epsilon)}{2\ln(1/\rho)}+O(1)$; if
$\psi(g)\le Cg^{-\beta}$, then $T(d)=O(d^{-2\beta})$ and $\Ex<\infty$ for
$\beta>\tfrac12$.
\item[(ii)] If $T(d)\sim c\,d^{-\alpha}$ with $\alpha>0$, then
$d_\epsilon\sim(c/\epsilon)^{1/\alpha}$ and
\[
\Ex=\sum_{d\ge1}T(d)<\infty\iff\alpha>1
\iff \bar d<\infty .
\]
\end{enumerate}
\end{theorem}
\begin{proof}
(i) The far past $X_{-\infty}^{t-d}$ and $X_t$ are separated by $g=d-1$
symbols. By \eqref{eq:psimix},
$r(x)\eqdef P(X_t{=}x\mid A)/P(X_t{=}x)\in[1-\psi(g),1+\psi(g)]$ for every
past cylinder event $A$ of positive probability, hence, by martingale
convergence, for the regular conditional law $p(\cdot\mid X_{-\infty}^{t-d})$
almost surely. Then
$\chi^2\bigl(p(\cdot\mid X_{-\infty}^{t-d})\,\|\,p\bigr)=\sum_xp(x)(r(x)-1)^2
\le\psi(g)^2$, and $D_{\mathrm{KL}}\le\ln(1+\chi^2)$ nats by Jensen; averaging
over the past gives the bound, and the rates follow by summation and
inversion. (ii) is $\sum_dd^{-\alpha}<\infty\iff\alpha>1$, with
$\bar d=\Ex/\Iinf$ inheriting the threshold.
\end{proof}

For a finite ergodic chain, $\psi(g)=\max_{i,j}|P^{g+1}_{ij}/\pi_j-1|$ (with $g$ symbols in between, $g+1$ transitions) decays
as $|\lambda_2|^{g}$ up to a polynomial (Jordan) factor, so (i) reproduces the
doubled exponent of Prop.~\ref{prop:markov} with $\rho=|\lambda_2|$: in both
cases the square arises because the deviation of the conditional law from the
marginal enters mutual information only at second order
(App.~\ref{app:gapped}). The geometric rows of Table~\ref{tab:eps} therefore
coincide. The two regimes of Thm.~\ref{thm:mixing} are benchmarks, not a
dichotomy: intermediate (stretched-exponential, log-corrected) decay is
possible.

Since $\Iinf\le\log K$ is always finite on a finite alphabet, the only
divergence available is that of the aggregate $\Ex$ (equivalently, the mean
range $\bar d$): the boundary $\alpha=1$ separates short-memory sources with
a finite mean influence range from long-memory sources whose predictive
structure has no typical scale---the finite-alphabet signature of
sub-extensive predictive information~\cite{bialek2001}.

The mean range is available in closed form in the two regimes.

\begin{corollary}[Mean range]
\label{cor:meanrange}
For geometric decay $T(d)=\Iinf\,\rho^{\,d-1}$,
$\Ex=\Iinf/(1-\rho)$ and $\bar d=1/(1-\rho)$. 
For exact power-law decay $T(d)=\Iinf\,d^{-\alpha}$ for every
$d\ge1$, with $\alpha>1$, $\bar d=\zeta(\alpha)<\infty$ and
$\bar d\sim(\alpha-1)^{-1}$ as $\alpha\downarrow1$.

\end{corollary}
\begin{proof}
For geometric decay, $\Delta(d)=T(d)-T(d+1)=\Iinf\rho^{d-1}(1-\rho)$, so
$\sum_{d\ge1}\Delta(d)=\Iinf$ and, by Lemma~\ref{lem:moment},
$\Ex=\sum_{d\ge1}d\,\Delta(d)=\Iinf(1-\rho)\sum_{d\ge1}d\rho^{d-1}
=\Iinf/(1-\rho)$, whence $\bar d=\Ex/\Iinf=1/(1-\rho)$. For exact power-law
decay, $T(1)=\Iinf$ fixes the constant, so $\Ex=\sum_{d\ge1}T(d)
=\Iinf\zeta(\alpha)$ for $\alpha>1$, and $\bar d=\zeta(\alpha)\sim(\alpha-1)^{-1}$
as $\alpha\downarrow1$.
\end{proof}

\subsection{Hidden Markov sources}

Realistic sources (including language) are better modeled as functions of a
latent chain. For the gapped object this makes the decay \emph{cleaner}
than for the accumulated one: no filter-stability constant is needed.

\begin{theorem}[HMM decay]
\label{thm:hmm}
Let $X_t=f(S_t)$ with $S_t$ a finite irreducible aperiodic Markov chain,
$|\lambda_2|<1$. Then
$T(d)=\I(X_t;X_{-\infty}^{t-d})=O\bigl(d^{2(m-1)}|\lambda_2|^{2d}\bigr)$, and,
under Assumption~\ref{ass:spec},
\[
T(d)=\Theta\!\left(|\lambda_2|^{2d}\right),
\]
governed by the latent spectral gap through the data-processing chain
$X_{-\infty}^{t-d}-S_{t-d}-S_t-X_t$.
\end{theorem}
\begin{proof}
By the latent Markov structure, $\I(X_t;X_{-\infty}^{t-d})\le
\I(S_t;S_{t-d})$, 
  and the latter is $O\bigl(d^{2(m-1)}|\lambda_2|^{2d}\bigr)$
by Appendix~\ref{app:nonrev}. Under Assumption~\ref{ass:spec}, $m=1$.
 A matching lower bound holds under
Assumption~\ref{ass:spec}, i.e.\ when the emission preserves the sub-dominant
mode; it is proved in Appendix~\ref{app:gapped} by
reducing $T(d)$ to the observed two-point information $\I(X_t;X_{t-d})$.
\end{proof}

Under Assumption~\ref{ass:spec}, the bound
$T(d)=\Theta(|\lambda_2|^{2d})$ also implies $T(d)>0$
for every finite $d$: it gives positivity for all sufficiently
large gaps, and monotonicity gives positivity at every smaller
gap. Under the same assumption, the effective delay satisfies
\[
d_\epsilon=
\frac{\ln(1/\epsilon)}{2\ln(1/|\lambda_2|)}+O(1),
\qquad \epsilon\downarrow0.
\]

To reach the power-law regime of Theorem~\ref{thm:mixing}(ii) one needs
either criticality ($|\lambda_2|\to1$) or unboundedly many latent states
(hierarchical or grammatical structure~\cite{lin2017}), where analytic
methods for hidden-Markov quantities~\cite{jacquet2008,drmota2023} become
the relevant tool.

\subsection{Finite data: the detectable range}
\label{sec:detect}

\emph{The question.} With $n$ samples, up to which gap can temporal
information be told apart from estimation noise?

\emph{The floor.} A block-$k$ plug-in estimate of $T_k(d)$ from $n$
independent replications of a symbol--block pair with positive cell
probabilities has, under independence of symbol and block, bias
\begin{equation}
\epsilon_n=\frac{(K-1)(K^k-1)}{2n\ln2}\asymp\frac{K^{k+1}}{n}
\label{eq:floor}
\end{equation}
\cite{miller1955,treves1995,paninski2003}, and fluctuates on the same scale:
$2n\ln2\cdot\widehat\I$ is asymptotically $\chi^2_{(K-1)(K^k-1)}$, so a
significance threshold is a $\chi^2$ quantile divided by $2n\ln2$. The bias
can be corrected, but the fluctuation cannot; $\epsilon_n$ is therefore a
detection floor. (For samples from one dependent time series the $\chi^2$
calibration is asymptotic and needs separate justification.) We take the
floor as given and define the detectable range
\[
d_{\max}(n)\eqdef\max\{d\ge1:\,T(d)\ge\epsilon_n\},
\]
which is well defined because $T$ is non-increasing (Prop.~\ref{prop:decay}),
so $\{d:T(d)\ge\epsilon_n\}$ is an initial segment.

\begin{theorem}[Detectable range]
\label{thm:detect}
Let $\epsilon_n\to0$. If $c_1\rho^d\le T(d)\le c_2\rho^d$ for some
$\rho\in(0,1)$, then
\[
d_{\max}(n)=\frac{\ln(1/\epsilon_n)}{\ln(1/\rho)}+O(1);
\]
if $c_1d^{-\alpha}\le T(d)\le c_2d^{-\alpha}$ for some $\alpha>0$, then
$d_{\max}(n)=\Theta\bigl(\epsilon_n^{-1/\alpha}\bigr)$. With the floor
\eqref{eq:floor} at fixed $K,k$, these are $\log_{1/\rho}n+O(1)$ and
$\Theta\bigl(n^{1/\alpha}\bigr)$.
\end{theorem}
\begin{proof}
Geometric case: $T(d)\ge\epsilon_n$ holds whenever $c_1\rho^d\ge\epsilon_n$,
i.e.\ $d\le\ln(c_1/\epsilon_n)/\ln(1/\rho)$, and fails whenever
$c_2\rho^d<\epsilon_n$, i.e.\ $d>\ln(c_2/\epsilon_n)/\ln(1/\rho)$. Hence
$d_{\max}(n)$ lies between these two values, which differ by the constant
$\ln(c_2/c_1)/\ln(1/\rho)$. Power-law case: the same argument gives
$(c_1/\epsilon_n)^{1/\alpha}-1\le d_{\max}(n)\le(c_2/\epsilon_n)^{1/\alpha}$.
Substituting $\epsilon_n\asymp K^{k+1}/n$ gives the last statement.
\end{proof}

A block-$k$ estimator sees only $T_k(d)\le T(d)$, so
Thm.~\ref{thm:detect} is an upper bound on the gap it detects; for an
order-$1$ source and $k=1$ the two coincide.

Short-memory influence is resolvable only to logarithmic range in the data;
long-memory influence to a power of the data. Sec.~\ref{sec:num} exhibits
both.

\subsection{A spectral unification}
\label{sec:spectral}

So far the two universality classes of Fig.~\ref{fig:classes} have been
reached by separate routes: an isolated spectral gap gave geometric decay
(Prop.~\ref{prop:markov}, Thm.~\ref{thm:hmm}), while a mixing rate gave the
geometric and power-law benchmarks (Thm.~\ref{thm:mixing}). We show both are
faces of a single representation, motivate it from the reversible case, and
then read both regimes off it.

\emph{Motivating example.} For a reversible kernel, Appendix~\ref{app:gapped}
evaluates the gapped mutual information, to leading order, as a sum of
geometric modes,
\begin{equation}
T(d)=\frac{1}{2\ln2}\sum_{k\ge2}\lambda_k^{2d}+o\!\left(|\lambda_2|^{2d}\right).
\label{eq:pointmass}
\end{equation}
The constant is not spectral: for weak dependence mutual information obeys
$\I\approx\tfrac12\chi^2$ in nats (the first-order term vanishes by
$\pi$-orthogonality of the eigenfunctions), with
$\chi^2=\sum_{k\ge2}\lambda_k^{2d}$ the $\chi^2$-divergence between the
joint law of $(X_t,X_{t-d})$ and the product of its marginals; the
$\tfrac1{\ln2}$ rescales nats to bits, giving $\tfrac1{2\ln2}$. Now set
$\mu_k=\lambda_k^{2}\in[0,1]$, a \emph{relaxation rate}: each $\mu_k^{d}$ is
that mode's geometric decay across the gap, and \eqref{eq:pointmass} says
$T(d)$ is a weighted sum of such decays, one per spectral mode. Collecting
the weights into a measure $\nu_0=\tfrac1{2\ln2}\sum_{k\ge2}\delta_{\lambda_k^2}$
turns the sum into an integral, $T(d)=\int_0^1\mu^{d}\,d\nu_0(\mu)$ to
leading order. For the symmetric binary chain this holds \emph{exactly},
with atoms at $\mu=\lambda_2^{2m}$, $m\ge1$ (Appendix~\ref{app:gapped});
\eqref{eq:pointmass} keeps only $m=1$.

A finite chain has finitely many modes, so the top rate $\mu=|\lambda_2|^2<1$
dominates \eqref{eq:pointmass} and $T(d)$ decays geometrically. The
power-law regime of Thm.~\ref{thm:mixing}(ii) requires \emph{unboundedly
many} modes (criticality, or hierarchical latent structure~\cite{lin2017}),
where the discrete rates merge into a continuum accumulating at $\mu=1$.
This is exactly the generalization the following definition allows: an
arbitrary finite measure $\nu$ in place of the point masses $\nu_0$.

The geometric law just read off \eqref{eq:pointmass} was derived for a
reversible kernel, but neither the decay rate nor its \emph{doubling} needs
reversibility. Before turning to the continuum limit we record this
robustness, which underwrites the ``$\Theta(|\lambda_2|^{2d})$'' rate used
throughout Prop.~\ref{prop:markov} and Thm.~\ref{thm:hmm}.

\begin{proposition}[Square law without reversibility]
\label{prop:nonrev}
Let $P$ be an irreducible, aperiodic kernel on a finite state space, with
sub-dominant eigenvalue $\lambda_2$ ($0<|\lambda_2|<1$). For all sufficiently large $d$, its two-point information obeys
\[
c\,|\lambda_2|^{2d}\le\I(X_0;X_d)\le C\,d^{2(m-1)}|\lambda_2|^{2d},
\]
with $m$ the largest Jordan block at modulus $|\lambda_2|$; in particular
$\I(X_0;X_d)=\Theta(|\lambda_2|^{2d})$ when $m=1$.
\end{proposition}
\begin{proof}
See Appendix~\ref{app:nonrev}.
\end{proof}
Consequently the geometric rate of
Prop.~\ref{prop:markov} and Thm.~\ref{thm:hmm} holds with \emph{no}
reversibility assumption: the exponent doubling is forced by stochasticity
and stationarity alone, and reversibility serves only to evaluate the
constant $\tfrac1{2\ln2}\sum_{k\ge2}\lambda_k^{2d}$ of \eqref{eq:pointmass}.

\begin{definition}[Spectral measure of temporal information]
\label{def:spectral}
$T(d)$ \emph{admits a spectral representation} if there is a finite positive
measure $\nu$ on $[0,1]$, the \emph{spectral measure}, with
\[
T(d)=\int_0^1\mu^{d}\,d\nu(\mu),\qquad d\ge1 .
\]
Each $\mu=\lambda^2$ is a relaxation rate and $\mu^{d}$ its decay across the
gap; the point mass $\nu_0$ of \eqref{eq:pointmass} is the finite-state case.
\end{definition}

An \emph{atom} of $\nu$ is a point $\mu_0$ with $\nu(\{\mu_0\})>0$: a point
mass at a single decay factor, contributing the pure geometric decay
$\nu(\{\mu_0\})\,\mu_0^{d}$ to $T(d)$. A finite reversible chain gives
finitely many atoms, at $\mu_k=\lambda_k^2$ (\eqref{eq:pointmass}); the
symmetric binary chain gives infinitely many, at $\lambda_2^{2m}$,
accumulating at $0$. A power law needs instead a continuum of decay factors
approaching $1$, i.e., mass of $\nu$ near $\mu=1$ that no finite set of
atoms provides.

\begin{remark}[Which $T(d)$ admit a spectral measure]
\label{rem:hausdorff}
By Hausdorff's moment theorem, $T(d)$ has the representation of
Def.~\ref{def:spectral}  only if 
$\{T(d)\}_{d\ge1}$ is \emph{completely monotone},
i.e.\ every iterated decrement is non-negative: $T(d)\ge0$,
$T(d)-T(d+1)=\Delta(d)\ge0$, $\Delta(d)-\Delta(d+1)\ge0$, and so on. The first
two are Prop.~\ref{prop:decay}; the representation asks the same at all higher
orders---a strengthening of plain monotone decay. Conversely, by the same
theorem a completely monotone $\{T(d)\}_{d\ge1}$ has the form
$T(d)=\int_0^1\mu^{d-1}\,d\sigma(\mu)$ for a finite measure $\sigma$, which is
Def.~\ref{def:spectral} whenever $\int\mu^{-1}d\sigma(\mu)<\infty$.
\end{remark}

For fully observed reversible finite-state Markov chains, the
quadratic approximation gives a positive spectral representation
to leading order; reversibility is sufficient, but not necessary.
For a non-reversible chain with complex
$\lambda_2=|\lambda_2|e^{i\vartheta}$, the leading term of $\chi^2$
can take the form
$|\lambda_2|^{2d}\bigl(a+b\cos(2d\vartheta+\varphi)\bigr)$.
Thus $\Delta(d)$ may oscillate and complete monotonicity may fail,
although $T(d)$ is non-increasing. The exact representation of
Def.~\ref{def:spectral} remains an additional structural hypothesis, even for
reversible sources.

The decay class is then decided not by the source label but by the geometry
of $\nu$ near its top edge $\mu=1$: an isolated gap below $1$ forces
geometric decay, whereas mass accumulating at the edge forces a power law
whose exponent is set by the \emph{edge exponent} $s>0$, defined by
$\nu'(\mu)\sim C(1-\mu)^{s-1}$ as $\mu\to1^-$: the smaller $s$, the more
mass near $\mu=1$, i.e., the more slowly decaying modes.

\begin{theorem}[Spectral characterization]
\label{thm:spectral}
Let $T(d)$ admit the spectral representation of Def.~\ref{def:spectral}, and
let $\mu^\star\eqdef\sup\operatorname{supp}\nu$.
(i) If $\mu^\star<1$, then $\lim_dT(d)^{1/d}=\mu^\star$, and
$T(d)=\Theta(\mu^{\star d})$ if $\mu^\star$ is an atom.
(ii) If $\mu^\star=1$ and $\nu$ has edge exponent $s$, then
$T(d)\sim C\,\Gamma(s)\,d^{-s}$: a power law with decay exponent $\alpha=s$.
\end{theorem}
\begin{proof}
If $\mu^\star<1$, then for every $\delta\in(0,\mu^\star)$,
$\nu([\mu^\star-\delta,\mu^\star])\,(\mu^\star-\delta)^d\le T(d)\le
\nu([0,1])\,(\mu^\star)^d$, and the left mass is positive by definition of the
support; hence $\lim_dT(d)^{1/d}=\mu^\star$. An atom of mass $w$ at
$\mu^\star$ gives $T(d)\ge w\,\mu^{\star d}$, hence $\Theta(\mu^{\star d})$.
For the edge case, substitute $v=1-\mu$ and split at a small $\delta$. The
part $\mu\le1-\delta$ contributes $O((1-\delta)^d)$. On $v\in[0,\delta]$,
$\mu^d=e^{d\ln(1-v)}=e^{-dv(1+O(v))}$ and $\nu'(\mu)=Cv^{s-1}(1+o(1))$, so by
Watson's lemma $\int_0^\delta e^{-dv}Cv^{s-1}\,dv=C\Gamma(s)d^{-s}(1+o(1))$.
Hence $T(d)\sim C\Gamma(s)d^{-s}$ and $\alpha=s$.
\end{proof}

Thus geometric decay comes from an isolated top atom (finite memory, HMM),
and power-law decay from an edge density at $\mu=1$, with decay exponent
equal to the edge exponent, $\alpha=s$. The mean range $\bar d$ is finite
iff $s>1$---the $\alpha=1$ threshold of Thm.~\ref{thm:mixing}, read at the
spectral level.

The same representation resolves how predictive information is
distributed over lags. Let $\Delta^{(0)}(d)=T(d)$ and
$\Delta^{(k)}(d)=\Delta^{(k-1)}(d)-\Delta^{(k-1)}(d+1)$ be the iterated
decrements, so that $\Delta^{(1)}(d)=\Delta(d)$ is the conditioned decrement
of Prop.~\ref{prop:decay}.

\begin{proposition}[Decrement hierarchy and screening]
\label{prop:screen}
If $T(d)$ has spectral measure $\nu$ (Def.~\ref{def:spectral}), then
\[
\Delta^{(k)}(d)=\int_0^1\mu^{d}(1-\mu)^{k}\,d\nu(\mu)\ \ge0,
\]
the temporal information of the tilted measure $(1-\mu)^k\,d\nu$.
\end{proposition}
\begin{proof}
$\Delta^{(k)}(d)=(I-S)^{k}T(d)$ with the shift $S:T(d)\mapsto T(d+1)$ acting
as multiplication by $\mu$ inside the integral, whence the $(1-\mu)^k$ factor
and non-negativity. The tilted measure has edge exponent $s+k$,
so Watson's lemma (proof of Thm.~\ref{thm:spectral}) gives $d^{-(s+k)}$; the geometric
case is dominated by the top atom $\mu^\star$.
\end{proof}
Hence, if $\nu$ has edge exponent $s$,
$\Delta^{(k)}(d)\sim C\,\Gamma(s+k)\,d^{-(s+k)}$ for long memory,
while $\Delta^{(k)}(d)=\Theta\!\bigl((1-\mu^\star)^{k}\mu^{\star d}\bigr)$ for
an isolated top atom $\mu^\star<1$. In particular the conditioned decrement
$\Delta(d)=\I(X_t;X_{t-d}\mid X_{-\infty}^{t-d-1})$ decays one power faster
than $T(d)$ in the long-memory phase, $\Delta(d)/T(d)\sim s/d\to0$, and at
the same geometric rate otherwise. Under long memory the far-past information
is spread over many lags, so the lag-$d$ symbol's own contribution given the
older past is a vanishing fraction of $T(d)$; under geometric decay a fixed
fraction sits at each lag.  (The effect of conditioning on the intervening symbols
is quantified by the signed co-information $\mathcal I(d)$
in~\eqref{eq:resid}.)

\begin{remark}[Log-convexity and a consistency test]
\label{rem:logconvex}
Cauchy--Schwarz on $\nu$ gives $T(d)^2\le T(d-1)\,T(d+1)$: $\{T(d)\}$ is
\emph{log-convex}, so the one-step ratio $T(d{+}1)/T(d)$ is non-decreasing and
rises to the spectral edge $\mu^\star=\sup\operatorname{supp}\nu$. Any
estimate violating $T(d)^2\le T(d-1)T(d+1)$ is inconsistent with a spectral
(completely monotone) source---a cheap diagnostic for estimator artifacts (for non-reversible finite
chains the test can fail without any artifact; see the remark after
Remark~\ref{rem:hausdorff}).
\end{remark}

Collecting the per-class results derived above, Table~\ref{tab:eps} gives
the effective delay $d_\epsilon$ of Def.~\ref{def:ranges}, obtained by
inverting $T(d_\epsilon)=\epsilon$ in each regime (i.i.d.\ and Markov from
Prop.~\ref{prop:markov}, hidden Markov from Thm.~\ref{thm:hmm}, mixing from
Thm.~\ref{thm:mixing}).

\begin{table}[t]
\centering
\caption{Effective delay $d_\epsilon=\min\{d:T(d)\le\epsilon\}$
across the four source classes. The Markov/HMM row assumes
Assumption~\ref{ass:spec}.}

\label{tab:eps}
\renewcommand{\arraystretch}{1.5}
\begin{tabular}{l|c|c}
\hline
Class & $T(d)$ & $d_\epsilon$\\
\hline
i.i.d. & $0$ & $1$\\
Markov / HMM & $C\,|\lambda_2|^{2d}$
& $\dfrac{\ln(1/\epsilon)}{2\ln(1/|\lambda_2|)}+O(1)$\\
geom.\ $\psi$-mixing & $O(\rho^{\,2d})$
& $\le\dfrac{\ln(1/\epsilon)}{2\ln(1/\rho)}+O(1)$\\
power law & $c\,d^{-\alpha}$ & $(c/\epsilon)^{1/\alpha}$\\
\hline
\end{tabular}
\end{table}

\begin{remark}[Two regimes of the effective delay]
\label{rem:eps}
The effective delay grows \emph{logarithmically} in the resolution
$1/\epsilon$ for short-memory (geometric) sources and \emph{polynomially},
as $\epsilon^{-1/\alpha}$, for long-memory (power-law) sources---the same
$\alpha=1$ dichotomy that governs $\Ex$ and $\bar d$
(Thm.~\ref{thm:mixing}), now read at a single tolerance. Halving $\epsilon$
\emph{adds} the constant $\ln2/\bigl(2\ln(1/|\lambda_2|)\bigr)$ to a
geometric delay but \emph{multiplies} a power-law delay by $2^{1/\alpha}$.
Under finite data $d_\epsilon$ is observable only up to the detectable range
$d_{\max}(n)$ of Thm.~\ref{thm:detect}: taking $\epsilon$ below the
estimation floor $\epsilon_n$ returns $d_{\max}(n)$, not the source. On the
text corpus of Sec.~\ref{sec:num} ($\alpha\approx1.9$ for the two-point
curve over $d\in[2,20]$, floor $\epsilon_n=0.0026$) the two-point estimator gives
$d_{0.05}\approx9$ characters.
\end{remark}
\emph{Finite termination.}
A non-i.i.d.\ source may instead have
$d_0=\min\{d\ge1:T(d)=0\}<\infty$. Then $d_0\ge2$ and,
by monotonicity, $T(d)=0$ for every $d\ge d_0$. Consequently,
\[
d_\epsilon=d_0
\qquad\text{for }0<\epsilon<T(d_0-1).
\]
No gap $d\ge d_0$ can exceed the positive threshold used to
define the detectable range. Thus the logarithmic and
power-law range formulas concern the stated positive-tail
regimes; sources with finite termination have bounded ranges.

\begin{figure}[t]
\centering
\includegraphics[width=\textwidth]{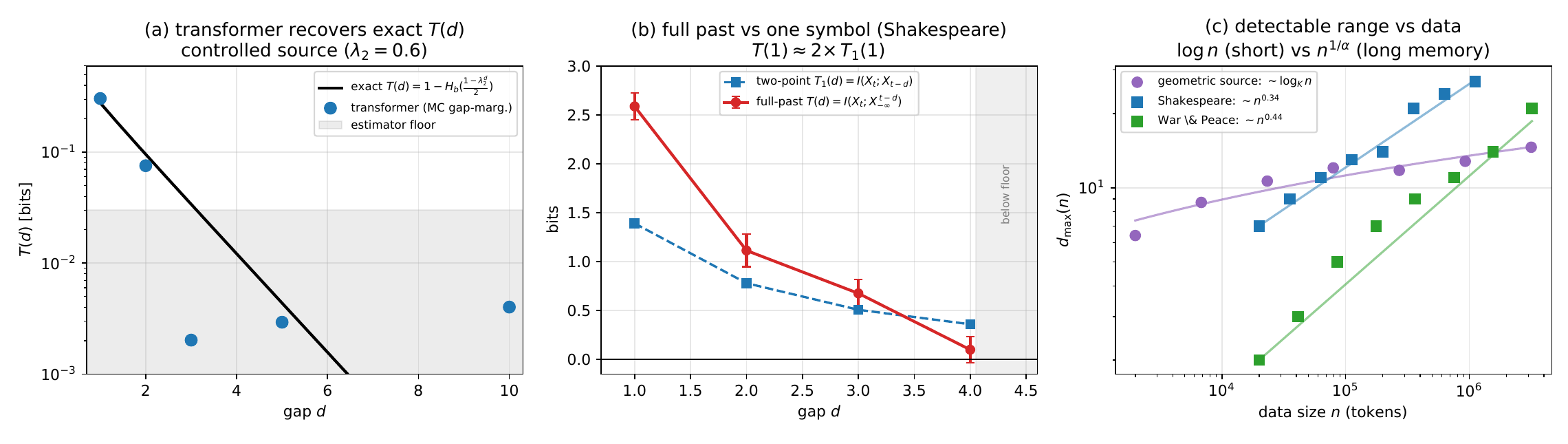}
\caption{Temporal information: theory meets data. (a)~A small character
transformer trained on a controlled source ($\lambda_2{=}0.6$), read out by
masked-gap Monte-Carlo marginalization of the $d-1$ intervening tokens,
gives $\widehat T(d)$, which recovers the exact
$T(d)=1-\Hb\!\left((1-\lambda_2^{\,d})/2\right)$ (black, theory) above the
estimator floor (shaded). (b)~On Shakespeare (held-out) the same estimate
gives $\widehat T(d)$, a lower bound on the full-past
$T(d)=\I(X_t;X_{-\infty}^{t-d})$, which exceeds the two-point $T_1(d)=\I(X_t;X_{t-d})$ by
$\approx2\times$ at small $d$; both decay, and beyond $d\approx4$ the model
estimate is below its noise floor (a context-swap control,
Sec.~\ref{sec:num}, certifies the signal is genuine). (c)~The detectable
range $d_{\max}(n)$ versus data size $n$ (tokens): $\log_{1/\rho}n$ for a
geometric source, where the fitted slope $0.99\ln n$ matches the
parameter-free prediction $\ln n/(2\ln(1/|\lambda_2|))\approx0.98\ln n$ of
Thm.~\ref{thm:detect}, and $n^{1/\alpha}$ for natural text (Shakespeare,
War~\&~Peace), with fitted exponents $0.34$ and $0.44$.}
\label{fig:exp}
\end{figure}

\section{Numerical Results}
\label{sec:num}

Figure~\ref{fig:exp} summarizes the experiments. They test three
predictions of Sec.~\ref{sec:theory}. (a)~On a source with known $T(d)$, a
model-based estimate $\widehat T(d)$ should recover $T(d)$ wherever it clears
its estimation floor. (b)~On natural text, the full-past $T(d)$ should exceed
the two-point information $T_1(d)=\I(X_t;X_{t-d})$, since $T_1(d)\le T(d)$
by \eqref{eq:hmmsandwich}, and both should decay until they reach their
floors. (c)~The detectable range should grow as $\log_{1/\rho}n$ for a
geometric source and as $n^{1/\alpha}$ for text (Thm.~\ref{thm:detect}). We
use two estimators: a \emph{plug-in} estimate of $T_1(d)$, which exposes the
floor $\epsilon_n$, and a \emph{model-based} estimate $\widehat T(d)$, which
sees the whole past $X_{-\infty}^{t-d}$ but only \emph{lower-bounds} $T(d)$.
Theory enters each panel as follows: in (a) the exact $T(d)$ is known in
closed form; in (b) theory predicts no curve for text, only the ordering
$T_1(d)\le T(d)$ and the plug-in floor $\epsilon_n$; in (c) the geometric
source has the parameter-free prediction
$d_{\max}(n)\approx\ln n/\bigl(2\ln(1/|\lambda_2|)\bigr)$, while for text
the exponent $1/\alpha$ is fitted.

\paragraph{Setup and the plug-in floor}
The corpus is character-level ($N=1{,}115{,}394$, $K=65$, $H(X_t)=4.78$
bits). As an a-priori check on Thm.~\ref{thm:detect}, the two-point plug-in
$T_1(d)=\I(X_t;X_{t-d})$ (equal to $T(d)$ only for an order-$1$ source)
follows a power law over $d\in[2,20]$ and then flattens at the
\emph{predicted} floor $\epsilon_n=(K-1)^2/(2N\ln2)=0.0026$ bits---not
residual correlation but the mutual-information bias, matching to the digit
and holding across corpora of different $K,N$ (War~\&~Peace, $K{=}82$; Python
source, $K{=}97$), each at its own $\epsilon_n$. This fixes the plug-in
detectable range at $d_{\max}\approx20$--$30$; the full-past estimator below
reaches further per symbol but carries its own, higher, floor.

\paragraph{Model-based estimator of the full-past $T(d)$}
The two-point functional sees only one symbol, whereas the definition asks
for the \emph{entire} past $X_{-\infty}^{t-d}$. We lower-bound the full-past
$T(d)=H(X_t)-H(X_t\mid X_{-\infty}^{t-d})$ with a small autoregressive
character transformer ($3$ layers, $4$ heads, width $160$, context $128$)
trained on the corpus and read out by the \emph{masked-gap} protocol:
conditioning on tokens up to $t-d$, we Monte-Carlo marginalize the $d-1$
intervening tokens $X_{t-d+1}^{t-1}$ by sampling them from
the model $p_\theta$, forming
\[
q(x_t\mid x_{-\infty}^{t-d})=\mathbb E\bigl[p_\theta(x_t\mid x_{-\infty}^{t-d},X_{t-d+1}^{t-1})\bigr],
\]
the expectation being over $X_{t-d+1}^{t-1}\sim p_\theta(\cdot\mid
x_{-\infty}^{t-d})$, and set $\widehat T(d)=H(X_t)+\mathbb E[\log_2 q]$,
with $H(X_t)$ from symbol frequencies and the outer expectation over
held-out text.\footnote{We marginalize $X_{t-d+1}^{t-1}$ by
\emph{sampling} rather than by attention-masking the $d-1$ intervening
positions. The mask-based estimate is invalid for two reasons: fused attention
kernels silently coerce a shifted-triangular mask to a plain causal one; and,
more fundamentally, the prediction at a position is built from a \emph{query}
at that position, so the symbol adjacent to the target leaks regardless of the
mask. Gap-sampling---implemented with a KV cache for efficiency at large
$d$---has neither defect.} Since any model's cross-entropy upper-bounds the
true conditional entropy, $\widehat T(d)=T(d)-\bar D(d)\le T(d)$, where
$\bar D(d)$ is the model's average KL divergence from the true gapped
posterior (Prop.~\ref{prop:shortfall}): $\widehat T(d)$ is a \emph{lower
bound} on the source's $T(d)$, up to sampling error.

\paragraph{Validation on a controlled source}
On a symmetric-binary source ($\lambda_2=0.6$), whose
$T(d)=1-\Hb\!\left((1-\lambda_2^{\,d})/2\right)$ is known in closed form, the
estimate $\widehat T(d)$ of the transformer matches the exact curve at the
gaps where $T(d)$ clears the estimator floor ($d=1,2$; Fig.~\ref{fig:exp}a); below
the floor the estimate carries no information about $T(d)$.

\paragraph{Full past versus one symbol}
On the text corpus the model-based $\widehat T(d)$ exceeds the two-point
$T_1(d)$ by a factor $\approx2$ at small $d$ (Table~\ref{tab:td},
Fig.~\ref{fig:exp}b): $\widehat T(1)\approx2.6$ bits---the model's estimate of $\Iinf=H(X_t)-\Hbar$---against
$T_1(1)=1.39$, the single-symbol mutual information. The whole recent past
carries far more predictive information than any one symbol, exactly the
$\Iinf$-versus-pairwise distinction of Prop.~\ref{prop:decay}. At $d\ge3$ the
estimate falls below $T_1(d)$; since $T(d)\ge T_1(d)$ by
\eqref{eq:hmmsandwich}, the model-based estimate is loose there, and the best
available lower bound on the source's $T(d)$ is
$\max\{\widehat T(d),\,T_1(d)-\epsilon_n\}$. The signal is
genuine, not a $d$-independent bias: a \emph{context-swap} control that
conditions on an \emph{unrelated} far past collapses the estimate
($T_{\mathrm{swap}}\ll0$, e.g.\ $-6.9,\,-4.4,\,-1.8$ at $d=1,2,4$), so
$\widehat T(d)$ truly measures dependence on the specific past. Both curves decay; beyond
$d\approx4$ the small model's estimate sinks into its own noise floor, so the
genuine long-range power-law tail of language~\cite{lin2017}---the
small-$\alpha$ component that makes $\Ex$ diverge---lies beneath the
resolution of a CPU-scale character model and requires a larger model and a
longer-range corpus to resolve (Sec.~\ref{sec:disc}).

\begin{table}[t]
\centering
\caption{Model-based estimate $\widehat T(d)$ (transformer, masked-gap),
a lower bound on the full-past $T(d)$, versus the two-point plug-in
$T_1(d)$ on the text corpus (held-out). Beyond $d\approx4$ the model estimate is below its noise floor.}
\label{tab:td}
\begin{tabular}{l|cccc}
\hline
$d$ & 1 & 2 & 3 & 4\\
\hline
$\widehat T(d)$ (full past, lower bound) & $2.59$ & $1.11$ & $0.68$ & $0.10$\\
$T_1(d)$ (two-point) & $1.39$ & $0.78$ & $0.51$ & $0.36$\\
\hline
\end{tabular}
\end{table}

\paragraph{Detectable range and the meaning of $n$}
The detectable range $d_{\max}(n)=\max\{d:T(d)\gtrsim\epsilon_n\}$
(Thm.~\ref{thm:detect}) is data-limited, where $n$ is the \emph{amount of
data}, in tokens. The quantity plays two interchangeable roles: for the
plug-in estimator $n$ is the number of \emph{observed} tokens and
$\epsilon_n\propto1/n$; for a trained model $n$ is the number of
\emph{training} tokens and its estimation floor likewise shrinks with $n$. In
both cases $d_{\max}(n)$ grows as $\log_{1/\rho}n$ for short-memory (geometric)
sources and $n^{1/\alpha}$ for long-memory sources (Fig.~\ref{fig:exp}c): the
controlled geometric source gives $d_{\max}\approx0.99\ln n$, matching the
constant $\ln n/\bigl(2\ln(1/|\lambda_2|)\bigr)\approx0.98\ln n$ of
Thm.~\ref{thm:detect}, while natural text gives $d_{\max}\propto n^{1/\alpha}$
with fitted exponents $0.34$ (Shakespeare) and $0.44$ (War~\&~Peace). These correspond to effective $\alpha\approx2.9$ and $2.3$, steeper than
the $\alpha\approx1.9$ fitted over $d\in[2,20]$: the two-point curve is not a
single power law, and the data-scaling exponent is set by its \emph{local}
slope at the detection frontier, which steepens with $d$.
This is the data side of the effective-context-length question for
LLMs~\cite{shi2025}: the temporal depth a model can resolve is set by its
training data---logarithmically for short memory, polynomially for long.

\section{Applications: Temporal Information as an Instrument for
Architecture Evaluation}
\label{sec:apps}

The development so far describes a \emph{source}. We close with what we
consider the main application of the proposal: turning $T(d)$ around into an
instrument for a \emph{model}. The same functional that fingerprints a
source's memory can measure, in bits and against ground truth, how much
memory a sequence architecture carries across $d$ steps.

\subsection{Background: task metrics versus temporal information}

Memory---letting a distant past event bear on the present, i.e., using
delayed information to predict---is the axis along
which recurrent networks, transformers~\cite{vaswani2017}, and state-space
models (S4, Mamba)~\cite{gu2022,gu2023} are compared, and ``context length''
is now a headline specification. Yet the measurements in common use are
task-based: plant a fact (a ``needle'') far back and test
retrieval~\cite{hsieh2024}, score long-document accuracy~\cite{tay2021}, or plot validation loss against context length. These
are useful engineering checks but poor \emph{measurements of memory}: they are
\emph{indirect} (a downstream score conflates whether the information arrived
with whether the model could exploit it), \emph{unitless} (an accuracy or a
perplexity, not an amount of information), and \emph{confounded} (by the
corpus's own long-range statistics, by tokenization). Even the one
information-theoretic quantity in common use---the loss-versus-context
curve---is, for this purpose, the cumulative dual $G(d)$ of
\eqref{eq:Gdef}, which \emph{increases} to $\Iinf$ and saturates: dominated
by the near past that every architecture handles, it makes architectures with
very different long-range behaviour look alike. Shannon's discipline suggests
the remedy: probe the model with a source whose memory is known exactly, and
read the answer in bits. This is the program of memory curves for linear
dynamical networks~\cite{jaeger2001,white2004,ganguli2008}
(see also~\cite{collins2017}); $T(d)$ supplies a source-calibrated,
information-theoretic version for nonlinear sequence models.

\begin{figure}[t]
\centering
\includegraphics[width=\textwidth]{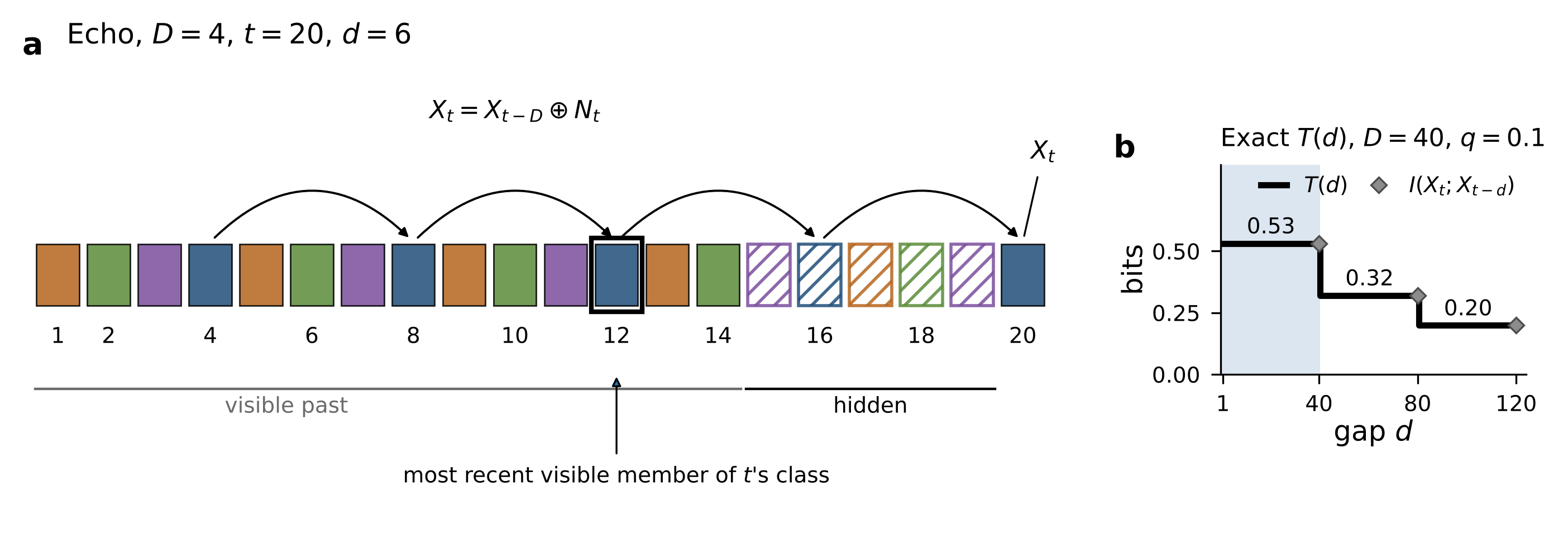}
\caption{The noisy echo. (a)~$X_t=X_{t-D}\oplus N_t$, shown for $D=4$,
$t=20$, $d=6$; colors mark residue classes mod $D$, and each symbol is a
noisy copy of the one $D$ back (arcs). Hiding the $d-1$ most recent symbols
$X_{t-d+1}^{t-1}$ (hatched) leaves, as the only useful part of the visible
past, the most recent visible member of $t$'s class, $X_{t-k^\star D}$ with
$k^\star=\lceil d/D\rceil$ (boxed). (b)~The resulting exact temporal
information for the experiment's source ($D=40$, $q=0.1$),
$T(d)=1-\Hb(p_{\lceil d/D\rceil})$ with $p_k=\frac12(1-(1-2q)^k)$
(Prop.~\ref{prop:echo}): a staircase, flat at $0.53$ bits on the plateau
$d\le D$ (shaded; the range tested in Fig.~\ref{fig:echo3}), then $0.32$ and
$0.20$ bits. The two-point information $\I(X_t;X_{t-d})$ (diamonds) is zero
except at $d=D,2D,3D$, so only the full-past $T(d)$ sees the plateau.}
\label{fig:echoproc}
\end{figure}

\subsection{The memory transfer function}

Let a model be any autoregressive next-symbol predictor $p_\theta$ with
parameters $\theta$---a transformer, a recurrent network, a state-space model
or a causal CNN; all that is used below is that it outputs
$p_\theta(x_t\mid x_{-\infty}^{t-1})$ and can sample from it. Throughout,
$p$ denotes the source and $p_\theta$ the model. Call the $d-1$ symbols
$X_{t-d+1}^{t-1}$ between the far past $X_{-\infty}^{t-d}$ and $X_t$ the
\emph{gap}. By the chain rule $p_\theta$ is a law on whole sequences, so,
exactly as for the source, it has a conditional
$p_\theta(x_t\mid x_{-\infty}^{t-d})$ of $X_t$ given the far past, with the
gap unseen.

\begin{definition}[Model temporal information]
\label{def:That}
The model temporal information at delay $d$ is
\begin{equation}
\widehat T(d)\eqdef H(X_t)-\mathbb E_p\!\left[-\log_2 p_\theta\!\left(X_t\mid
X_{-\infty}^{t-d}\right)\right],
\label{eq:That}
\end{equation}
the expectation being under the source $p$.
\end{definition}

We call $T(d)=H(X_t)-\mathbb E_p[-\log_2 p(X_t\mid X_{-\infty}^{t-d})]$ the
\emph{source} temporal information and $\widehat T(d)$ the \emph{model}
temporal information. The two differ only inside the logarithm: $T(d)$ uses
the true conditional, $\widehat T(d)$ the model's, and both are scored on
data from the source. Thus $\widehat T(d)$ is the number of bits about $X_t$
that the model's prediction actually extracts from information that is $d$
steps old.

\emph{Computation.} A trained network outputs only next-symbol conditionals,
so $p_\theta(x_t\mid x_{-\infty}^{t-d})$ is obtained by summing over the gap,
$p_\theta(x_t\mid x_{-\infty}^{t-d})=\mathbb E_{X_{t-d+1}^{t-1}\sim
p_\theta(\cdot\mid x_{-\infty}^{t-d})}\bigl[p_\theta(x_t\mid
x_{-\infty}^{t-d},X_{t-d+1}^{t-1})\bigr]$. With $K^{d-1}$ terms the sum is
estimated by Monte Carlo: draw $M$ gaps $X^{(1)},\dots,X^{(M)}$ from the
model, $p_\theta(\cdot\mid x_{-\infty}^{t-d})$, and set
\begin{equation}
q_\theta(x_t\mid x_{-\infty}^{t-d})\eqdef\frac1M\sum_{m=1}^M
p_\theta\bigl(x_t\mid x_{-\infty}^{t-d},X^{(m)}\bigr).
\label{eq:qtheta}
\end{equation}
This is the masked-gap protocol of Sec.~\ref{sec:num}: the model generates
the gap itself, as in autoregressive generation, and its predictions of $X_t$
are averaged. $q_\theta$ is unbiased for $p_\theta(x_t\mid x_{-\infty}^{t-d})$
and converges to it as $M\to\infty$; by Jensen's inequality
$\mathbb E\log_2 q_\theta\le\log_2 p_\theta(x_t\mid x_{-\infty}^{t-d})$, so
plugging $q_\theta$ into \eqref{eq:That} errs downward and the reported
value remains a lower bound on $\widehat T(d)$, hence on $T(d)$.

The model temporal information is exactly the source temporal information
minus the model's average divergence from the true conditional. Let
\begin{equation}
\bar D(d)\eqdef
\mathbb E\Bigl[D_{\mathrm{KL}}\bigl(p(\cdot\mid X_{-\infty}^{t-d})\,\big\|\,
p_\theta(\cdot\mid X_{-\infty}^{t-d})\bigr)\Bigr]\ \ge0,
\label{eq:Dbar}
\end{equation}
the expectation over $X_{-\infty}^{t-d}\sim p$.

\begin{proposition}[Shortfall identity]
\label{prop:shortfall}
$\widehat T(d)=T(d)-\bar D(d)$. Hence $\widehat T(d)\le T(d)$, with equality
iff $p_\theta(\cdot\mid X_{-\infty}^{t-d})=p(\cdot\mid X_{-\infty}^{t-d})$
almost surely.
\end{proposition}
\begin{proof}
Since $H(X_t)=\mathbb E[-\log_2 p(X_t)]$, \eqref{eq:That} reads
$\widehat T(d)=\mathbb E_p\bigl[\log_2 p_\theta(X_t\mid X_{-\infty}^{t-d})/p(X_t)\bigr]$.
Insert the true conditional $p(X_t\mid X_{-\infty}^{t-d})$ and split the log:
\[
\widehat T(d)=\mathbb E_p\!\Bigl[\log_2\tfrac{p(X_t\mid X_{-\infty}^{t-d})}{p(X_t)}\Bigr]
-\mathbb E_p\!\Bigl[\log_2\tfrac{p(X_t\mid X_{-\infty}^{t-d})}{p_\theta(X_t\mid X_{-\infty}^{t-d})}\Bigr].
\]
The first term is $\I(X_t;X_{-\infty}^{t-d})=T(d)$; the second is $\bar D(d)$
of \eqref{eq:Dbar}. Non-negativity of KL gives $\widehat T(d)\le T(d)$ and
its equality case.
\end{proof}

The shortfall $\bar D(d)$ is the model's, not the source's. When the source
is \emph{chosen} with $T(d)$ known in closed form, the two can be compared
directly.

\begin{definition}[Memory transfer function]
\label{def:mtf}
For a source of known $T(d)>0$ and a model with model temporal information
$\widehat T(d)$,
\[
\mathcal H(d)\eqdef\frac{\widehat T(d)}{T(d)}
=1-\frac{\bar D(d)}{T(d)}\ \le1.
\]
\end{definition}

\emph{Meaning.} At time $t-d$ the model knows the past up to $t-d$ and must
predict $X_t$ $d$ steps ahead, generating the gap itself, exactly as in
autoregressive generation; the information it uses is $d$ steps old. $T(d)$
is the most that $d$-steps-old information can tell about $X_t$: the
source's own loss from delay. $\widehat T(d)$ is what the model actually
extracts from it. So $\mathcal H(d)$ answers one question: what fraction of
the delayed information does the model still use? $\mathcal H(d)=1$ means
the model loses nothing beyond what the source itself loses; $\mathcal H(d)<1$
means it loses more because of the delay. How fast $\mathcal H(d)$ falls with
$d$ shows how fast the model's use of old information decays, and this is
the architecture's signature (Sec.~\ref{sec:echo}).

The lower end $\mathcal H(d)\ge0$ is not automatic: it holds iff
$\bar D(d)\le T(d)$, i.e., iff the model's past-conditioned prediction beats
the best constant one (whose log-loss is $H(X_t)$). A model miscalibrated on
the history can make $\mathcal H(d)<0$; the context-swap control of
Sec.~\ref{sec:num} induces this on purpose. For a competent model on its own
source, $\mathcal H(d)\in[0,1]$.

That $T(d)$, and not the cumulative $G(d)$, is the discriminating statistic
follows from the duality of Sec.~\ref{sec:prelim}: $G$ accumulates the
near-conditioned increments and saturates at $\Iinf$, while
$T(d)=\sum_{k\ge d}\Delta(k)$ keeps the whole remaining tail. Two models that
agree at short range but differ in a long-memory tail
$\Delta(k)\sim c\,\alpha\,k^{-\alpha-1}$ therefore differ by
$\Theta(d^{-\alpha})$ in $T(d)$ at every $d$, while their $G$ curves both
approach $\Iinf$.

\subsection{A calibrated source and a three-architecture study}
\label{sec:echo}

\emph{What to expect.} An ideal model has $\mathcal H\equiv1$. How close an
architecture can come, as a function of $d$, depends on how it carries the
symbol $X_{t-d}$ to time $t$. Self-attention links position $t-d$ to $t$
directly, in one hop, for every $d$ in its window (with positional
information one head can put all its weight on $t-d$ and copy $X_{t-d}$), so
nothing in the architecture decays with $d$: a \emph{flat}, all-pass pathway.
A causal CNN is also direct, flat up to its receptive field and blind beyond
it. A recurrent or state-space model, e.g.\ $h_t=Ah_{t-1}+BX_t+w_t$ with
noise $w_t$ and spectral radius $\gamma=\rho(A)<1$, must relay $X_{t-d}$
through $d$ noisy contractions: the signal shrinks like $\gamma^d$ and the
information, a squared signal-to-noise ratio, like $\gamma^{2d}$---the known
memory curves of linear networks~\cite{jaeger2001,white2004,ganguli2008}, and
the same square law as for Markov and hidden Markov sources
(Prop.~\ref{prop:markov}, Thm.~\ref{thm:hmm}): a \emph{low-pass} pathway.
Pushing $\gamma\to1$ (S4, LRU, Mamba~\cite{gu2022,orvieto2023,gu2023}) moves
the corner outward but keeps the geometric form. These are the two
fingerprints we look for in $\mathcal H(d)$.

\emph{What we do, in plain words.} We use a source whose $T(d)$ is known
exactly as a \emph{test signal}. We train each model on it in the same way,
then ask how many of the available bits of temporal information the model
actually delivers in its prediction of $X_t$ when the $d-1$ most recent
symbols are replaced by its own samples, as in autoregressive generation.
The source is chosen so that, over a range of $d$, all of its predictive
information sits in one symbol far back and none in the symbols in between;
$T(d)$ is then exactly constant there, and any shortfall of $\widehat T(d)$
is the model's, measured in bits.

To calibrate we need a source with $T(d)$ known. The \emph{noisy echo}
$X_t=X_{t-D}\oplus N_t$, $N_t\sim\mathrm{Bernoulli}(q)$, $q\in(0,1)$, and
$X_1^D$ i.i.d.\ uniform, is ideal, and it is the clean model of a common
situation: a table or interleaved stream read in one order but related along
another (a table serialized column by column, interleaved sensor or agent
logs, image patches in raster order). The relevant item lies $D$ positions
back, and the $D-1$ items in between are independent of it. Each symbol is a
noisy copy of the one $D$ steps back, and its $T(d)$ is a staircase
(Fig.~\ref{fig:echoproc}).

\begin{figure}[t]
\centering
\includegraphics[width=\textwidth]{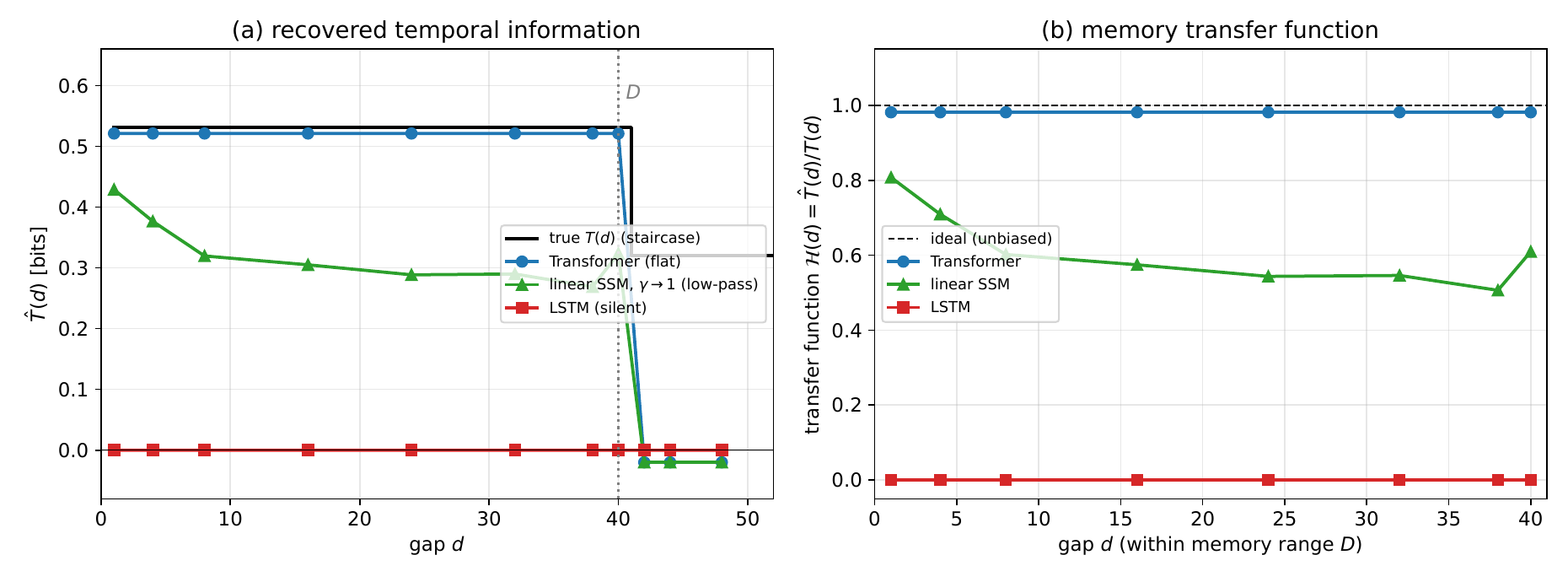}
\caption{Temporal information as an instrument. (a)~Recovered
$\widehat T(d)$ for three architectures against the exact $T(d)$
(black), noisy echo $D{=}40$, $q{=}0.1$; the full staircase is shown in
Fig.~\ref{fig:echoproc}b. (b)~The memory transfer function
$\mathcal H(d)=\widehat T(d)/T(d)$ on the plateau: attention flat (unbiased),
the linear SSM with poles $\gamma\!\to\!1$ low-pass (partial, smeared), the
LSTM ($2.3\times$ the parameters) silent. The three signatures are consistent
with the two pathways described above. On the
plateau the intervening $d-1$ symbols are independent of $X_t$, so $T(d)$ is
the full predictive information and $\mathcal H(d)$ is the fraction of it the
model carries past its own generated $X_{t-d+1}^{t-1}$.}
\label{fig:echo3}
\end{figure}

\begin{proposition}[Staircase $T(d)$ of the echo]
\label{prop:echo}
The echo splits into $D$ independent binary symmetric chains (one per residue
class mod $D$), so $X_t$ is uniform and stationary and
\begin{equation}
T(d)=1-\Hb\!\Bigl(\tfrac{1-(1-2q)^{\lceil d/D\rceil}}{2}\Bigr),
\label{eq:Techo}
\end{equation}
flat at $1-\Hb(q)$ for $1\le d\le D$ and stepping down every $D$.
\end{proposition}
\begin{proof}
For fixed residue $r$ the subsequence $(\dots,X_r,X_{r+D},\dots)$ is a binary
chain flipping w.p.\ $q$; distinct residues use disjoint noise, hence are
independent. A BSC with uniform input has uniform output, so each $X_t$ is
uniform and stationary. Truncating the past at $t-d$ reduces (Markov) to the
most recent class member $X_{t-D\lceil d/D\rceil}$; two members $k$
class-steps apart form a BSC with crossover $\tfrac12(1-(1-2q)^k)$ and
uniform-input information $1-\Hb$ of it. Set $k=\lceil d/D\rceil$. A full
proof is in Appendix~\ref{app:prop9}.
\end{proof}

The plateau is the point. For $d\le D$ the most recent $d-1$ symbols lie in
other residue classes, so $\I(X_t;X_{t-d+1}^{t-1})=0$: the recent context is
useless, and all of the predictive information,
$T(1)=\I(X_t;X_{-\infty}^{t-1})$, sits $D$ steps back. Hiding the irrelevant
symbols costs nothing, so $T(d)=T(1)$ across the plateau, and recovering it
requires transporting $X_{t-D}$ across them. The ordinary two-point
$\I(X_t;X_{t-d})$ is zero off multiples of $D$, so only the full-past $T(d)$
sees the plateau. On an echo
with $D{=}40$, $q{=}0.1$ (plateau $1-\Hb(0.1)=0.53$ bits, binary alphabet) we
train, by next-symbol prediction to equal budget, a transformer ($154$k
params, $3$ layers, window $N_w=64$), a diagonal linear SSM ($498$k, $|a|\to1$),
and an LSTM ($351$k)---the recurrent models given $2.3\times$ and $3.2\times$
the transformer's parameters, so their outcomes are not size handicaps---and
apply the identical masked-gap estimate \eqref{eq:qtheta}. Scoring loss on \emph{copyable}
positions ($\ge D$), the transformer reaches $0.49$ bits ($\approx$ the
optimum $\Hb(0.1)=0.47$), the SSM $0.55$, and the LSTM stalls at $1.00$.
Under the masked-gap estimate \eqref{eq:qtheta} the $d-1$ intervening symbols $X_{t-d+1}^{t-1}$ are sampled from the
model itself, exactly as in autoregressive generation. $\mathcal H(d)$ on the
plateau therefore measures whether the model's recall of an item $D$ back
survives $d-1$ tokens of its own output. At $d=D$ everything since the
relevant item is self-generated, which is the hardest point of the plateau.
Note what the plateau does and does not test. The needed symbol is always at
distance $D$, whatever $d$; what grows with $d$ is the number of
self-generated symbols between it and $X_t$. A contractive relay
therefore predicts an attenuation $\gamma^{2D}$ that is the same at every
point of the plateau---a \emph{level} $\mathcal H<1$ already at $d=1$---not a
slope; a slope across the plateau measures how well recall survives the
model's own output. Beyond the plateau the exact $T(d)$ steps down to
$1-\Hb(2q(1-q))\approx0.32$ bits for $D<d\le2D$, and to $\approx0.20$ bits
for $2D<d\le3D$ (Fig.~\ref{fig:echoproc}b).
Three transfer-function signatures emerge (Fig.~\ref{fig:echo3}),
consistent with the pathways above:
\begin{itemize}
\item \textbf{Transformer---flat/unbiased.} $\widehat T(d)$ tracks the
plateau ($0.52$ vs.\ $0.53$) for all $d\le D$, so $\mathcal H(d)\approx1$ on
the plateau: attention is the near-ideal instrument there, and its recall of
$X_{t-D}$ is unaffected by its own samples. Beyond $d=D$ the
estimate does not recover the second stair,
$1-\Hb\bigl(2q(1-q)\bigr)\approx0.32$ bits. Since $X_{t-2D}$ lies within the
window of the sampled $\widehat X_{t-D}$, a model that has learned the echo
could relay it through that sample; we therefore restrict the claim to the
plateau $d\le D$.
\item \textbf{Linear SSM ($\gamma\!\to\!1$)---low-pass.} $\widehat T(d)$ rolls
from $0.43$ to $\approx0.29$ across the plateau, so $\mathcal H$ declines from
$0.8$ to $0.55$. The shortfall at $d=1$ is incomplete recall, the level that a
contractive relay predicts; the further decline is drift, not the relay's
square law, since the state mixes the self-generated $X_{t-d+1}^{t-1}$ into the
recalled item. Its tunable corner reaches range $D$, but a fixed linear
kernel smears the delay and cannot do exact content recall---the honest
reason selective gating was added in Mamba (cf.\ the copying and recall gaps
of~\cite{jelassi2024,arora2023}).
\item \textbf{LSTM---silent.} Having failed to represent the dependency,
$\widehat T(d)=0$ at every gap and $\mathcal H\equiv0$, despite $2.3\times$
the transformer's parameters---a failure of training rather than of the
pathway, since gated recurrences can latch information indefinitely.
\end{itemize}

Since $T(d)=I_\infty$ for $1\le d\le D$, Proposition~\ref{prop:shortfall}
implies that any decrease in the population value
$\widehat T(d)$ across the plateau equals an increase in
the model's predictive KL divergence.
The plot therefore compares how the trained models' predictive
performance changes as intervening observations are replaced
by model-generated symbols, while the available source
information remains constant.

Two caveats bound the claim. The instrument is sharpest on controlled
sources, where $T(d)$ is known and the SNR high; on real corpora the far tail
sinks below $\epsilon_n$ and the estimate is only qualitative there. And a low
$\mathcal H(d)$ can mean ``cannot'' or ``not trained enough''---pairing the
empirical $\widehat T(d)$ with a pathway analysis, as above, helps separate
the two; the LSTM result is of the second kind.

\section{Discussion}
\label{sec:disc}

We proposed temporal information $T(d)=\I(X_t;X_{-\infty}^{t-d})$ as the
decaying observable for predictive range, with $T(1)=\Iinf$, $T(\infty)=0$,
and the mean range $\bar d=\Ex/\Iinf$ as its scalar summary. Across classes
$T(d)$ is a correlation-decay functional: geometric $|\lambda_2|^{2d}$ for
finite-order Markov and hidden Markov sources, power-law $d^{-\alpha}$ for
long-memory sources, with the boundary $\alpha=1$ separating finite from
infinite mean range and a detectable range that grows as $\log_{1/\rho}n$
or $n^{1/\alpha}$. Throughout, $T(d)$ measures how long information
persists; the context a predictor needs is the residual
$T^{\mathrm{res}}(d)$, and the two differ by the window--far-past redundancy
of \eqref{eq:resid}. The effective delay $d_\epsilon$ inherits the same
dichotomy: logarithmic in $1/\epsilon$ for geometric sources,
$\epsilon^{-1/\alpha}$ for long memory. On text, a masked-gap transformer
estimate lower-bounds the full-past $T(d)$ and shows it to exceed the
two-point mutual information at short range. Turned around, the same estimate
instruments sequence architectures: a controlled source of known $T(d)$
yields a calibrated memory transfer function that separates attention,
state-space, and recurrent memories (Sec.~\ref{sec:apps}).

Several problems remain open. (i) Exact $\alpha$ for critical HMM and
heavy-tailed renewal sources via the spectral-edge exponent of
Theorem~\ref{thm:spectral} and singularity analysis of the associated
generating functions~\cite{marzen2015,jacquet2008,drmota2023}. (ii)
Prop.~\ref{prop:screen} shows that for spectral sources the conditioned
decrement $\Delta(d)$ decays one power faster than $T(d)$ under long memory
and at the same rate in the geometric phase; extending this screening law
beyond completely monotone $T(d)$, and to the joint decay of the full
decrement hierarchy, remains open. (iii) The masked-gap protocol at scale on
pretrained LLMs, and the redundancy between the model's $T(d)$ and the
source's, is a concrete universal-prediction target; the estimate above is a
small-scale instance, and resolving the long-range tail---small at the
character level on a homogeneous corpus---calls for a larger model and a
longer-range or word-level corpus, where the full-past $T(d)$ should stay
above its floor well past the two-point range. (iv) For encoder (non-causal)
models, the two-sided range
$\I(X_t;X_{-\infty}^{t-d}\cup X_{t+d}^{\infty})$ gives a bidirectional
temporal information whose theory parallels the above.

\emph{Temporal information as value of information.} Under logarithmic loss,
$T(d)$ is precisely the value of age-$d$ data for predicting the present:
the reduction $H(X_t)-H(X_t\mid X_{-\infty}^{t-d})$ in expected coding cost,
so its complement $L(d)=\Iinf-T(d)$ is the cost of acting on information $d$
steps stale---a log-loss counterpart of the age-of-information
penalty~\cite{kaul2012,sun2019}. This reading also situates $T(d)$ as one edge of a
forward-looking object, the age--lead value
$V(d,h)=\I(X_{-\infty}^{t-d};X_t^{t+h-1})$, whose other boundary
($d{=}1,h{\to}\infty$) is the excess entropy; $V(d,h)$ collapses to $T(d)$
exactly when the present is a sufficient statistic (order-$1$ Markov), and
otherwise the horizon $h$ exposes latent structure that makes aged data
strictly more valuable.

\section*{Acknowledgment}
This work was partially supported by the NSF Center for Science of Information (CSoI) Grant CCF-0939370, by NSF Grants CCF-2006440, CCF-2007238, and CCF-2211423, and by a Google Research Grant.

\appendix

\section{Spectral computation for reversible sources:
the square law and the binary chain}
\label{app:gapped}

This appendix proves three results of the main text: the square law
\eqref{eq:pointmass} for a reversible chain (used in Prop.~\ref{prop:markov}
and Sec.~\ref{sec:spectral}), the upper and lower bounds of
Thm.~\ref{thm:hmm}, and the exact spectral measure of the symmetric binary
chain quoted in Sec.~\ref{sec:spectral}. Each is a separately headed
paragraph below.

\paragraph{Setup} Let $P$ be the transition kernel of the relevant
chain (the source itself in the Markov case, the state chain $S$ for
order-$r$ or hidden Markov sources), reversible with respect to its
stationary law $\pi$, i.e.\ $\pi_i P_{ij}=\pi_j P_{ji}$. Reversibility makes
$P$ self-adjoint on $\ell^2(\pi)$, so its eigenvalues are real,
$1=\lambda_1>|\lambda_2|\ge\cdots$, with a $\pi$-orthonormal eigenbasis
$\{\psi_k\}$, $\langle\psi_k,\psi_l\rangle_\pi\eqdef
\sum_i\pi_i\psi_k(i)\psi_l(i)=\delta_{kl}$ and $\psi_1\equiv1$. The $d$-step
kernel then has the spectral expansion
\begin{equation}
P^{d}_{ij}=\pi_j\sum_{k\ge1}\lambda_k^{d}\psi_k(i)\psi_k(j),
\label{eq:specexp}
\end{equation}
on which the computation rests.

\paragraph{Proof of \eqref{eq:pointmass}: the square law for a reversible
first-order chain}
For a first-order chain the Markov property gives
$X_t\perp X_{-\infty}^{t-d-1}\mid X_{t-d}$: once $X_{t-d}$ is known, the
symbols before it say nothing more about $X_t$. Hence the whole far past
reduces to its most recent symbol,
$T(d)=\I(X_t;X_{-\infty}^{t-d})=\I(X_t;X_{t-d})$, and by stationarity
$\I(X_t;X_{t-d})=\I(X_0;X_d)$. (For order $r$ the same holds with $X$
replaced by the state $S_u=X_{u-r+1}^u$, Prop.~\ref{prop:markov}; for a hidden
Markov source it fails, which is why Thm.~\ref{thm:hmm} needs the two bounds
below.) Under stationarity the joint law of
$(X_0,X_d)$ is $p(i,j)=\pi_i P^{d}_{ij}=\pi_i\pi_j(1+\epsilon_{ij})$, a
perturbation of the product $\pi_i\pi_j$ whose $k=1$ mode
($\lambda_1=1$, $\psi_1\equiv1$) is absorbed into the product, leaving
\begin{equation}
\epsilon_{ij}=\sum_{k\ge2}\lambda_k^{d}\psi_k(i)\psi_k(j)=O(|\lambda_2|^{d}).
\label{eq:eps}
\end{equation}
Two orthogonality facts drive the estimate: the eigenfunctions are
mean-zero, $\sum_i\pi_i\psi_k(i)=\langle\psi_k,\psi_1\rangle_\pi=0$ for
$k\ge2$, and orthonormal, $\sum_i\pi_i\psi_k(i)\psi_l(i)=\delta_{kl}$. In
nats,
\[
\ln2\cdot\I(X_0;X_d)
=\sum_{i,j}\pi_i\pi_j(1+\epsilon_{ij})\ln(1+\epsilon_{ij}),
\]
and $(1+\epsilon)\ln(1+\epsilon)=\epsilon+\tfrac12\epsilon^2+O(\epsilon^3)$.
The linear term vanishes,
\[
\sum_{i,j}\pi_i\pi_j\,\epsilon_{ij}
=\sum_{k\ge2}\lambda_k^{d}\Bigl(\sum_i\pi_i\psi_k(i)\Bigr)
\Bigl(\sum_j\pi_j\psi_k(j)\Bigr)=0
\]
by the mean-zero property, leaving the quadratic
\[
\ln2\cdot\I(X_0;X_d)=\tfrac12\sum_{i,j}\pi_i\pi_j\,\epsilon_{ij}^2
+o(|\lambda_2|^{2d}).
\]
The quadratic is exactly the $\chi^2$-divergence
$\chi^2\bigl(p_{X_0,X_d}\,\|\,\pi\otimes\pi\bigr)
=\sum_{i,j}\pi_i\pi_j\epsilon_{ij}^2$, and orthonormality collapses it to a
spectral sum,
\begin{equation*}
\begin{split}
\sum_{i,j}\pi_i\pi_j\,\epsilon_{ij}^2
&=\sum_{k,l\ge2}\lambda_k^{d}\lambda_l^{d}
\Bigl(\sum_i\pi_i\psi_k\psi_l\Bigr)\Bigl(\sum_j\pi_j\psi_k\psi_l\Bigr)\\
&=\sum_{k\ge2}\lambda_k^{2d}.
\end{split}
\end{equation*}
Restoring bits,
\begin{equation}
T(d)=\I(X_0;X_d)=\frac{1}{2\ln2}\sum_{k\ge2}\lambda_k^{2d}
+o(|\lambda_2|^{2d})=\Theta(|\lambda_2|^{2d}),
\label{eq:squarelaw}
\end{equation}
which is \eqref{eq:pointmass}. The constant $1/(2\ln2)$ is the
weak-dependence identity $\I\approx\tfrac12\chi^2$ nats, not a spectral
quantity; the spectral content is the \emph{square law}---the decay exponent
doubles from $|\lambda_2|^{d}$ in $\epsilon_{ij}$ to $|\lambda_2|^{2d}$ in
$T(d)$ precisely because the linear term is orthogonal to the constants and
drops. Setting $\mu_k=\lambda_k^2$ and
$\nu_0=\tfrac1{2\ln2}\sum_{k\ge2}\delta_{\lambda_k^2}$ writes
\eqref{eq:squarelaw} as $T(d)=\int_0^1\mu^{d}\,d\nu_0(\mu)$, the
finite-state instance of Def.~\ref{def:spectral}.

\paragraph{Proof of Theorem~\ref{thm:hmm}: upper bound} For an order-$r$ chain the
same computation applies to the state chain $S_u=X_{u-r+1}^{u}$; for a hidden
Markov source $X_t=f(S_t)$ the data-processing chain
$X_{-\infty}^{t-d}-S_{t-d}-S_t-X_t$ gives
$T(d)\le\I(S_t;S_{t-d})=\Theta(|\lambda_2|^{2d})$
(Thm.~\ref{thm:hmm})---the upper bound. The reversibility assumption enters
only through the \emph{clean spectral sum} $\sum_{k\ge2}\lambda_k^{2d}$; the
square law itself is universal. Appendix~\ref{app:nonrev}
(Prop.~\ref{prop:nonrev}) drops reversibility altogether: for an
arbitrary---possibly non-reversible, non-diagonalizable---finite kernel the
same second-order expansion still gives
$c|\lambda_2|^{2d}\le\I(X_0;X_d)\le Cd^{2(m-1)}|\lambda_2|^{2d}$, with
$|\lambda_2|$ the modulus of the sub-dominant eigenvalue and $m$ the largest
Jordan block at that modulus; only the weights change.

\paragraph{Proof of Theorem~\ref{thm:hmm}: lower bound} The
data-processing step only bounds $T(d)$ from above; the matching lower bound
does not require the whole past---a \emph{single} symbol already carries the
rate. Since $X_{t-d}$ is a coordinate of $X_{-\infty}^{t-d}$, monotonicity of
mutual information under coarsening of the conditioning variable gives the
sandwich
\begin{equation}
\I(X_t;X_{t-d})\;\le\;T(d)=\I(X_t;X_{-\infty}^{t-d})\;\le\;\I(S_t;S_{t-d}),
\label{eq:hmmsandwich}
\end{equation}
so it suffices to show the \emph{observed} two-point information
$\I(X_0;X_d)$ is $\Omega(|\lambda_2|^{2d})$, with a constant nonzero exactly
under the non-orthogonality hypothesis of Thm.~\ref{thm:hmm}. Assume, as in
Assumption~\ref{ass:spec}, $\lambda_2$ real and simple with
$|\lambda_3|<|\lambda_2|$. Push each
eigenfunction of \eqref{eq:specexp} forward through the emission,
\begin{equation}
\phi_k(a)\eqdef\!\!\sum_{i:f(i)=a}\!\!\pi_i\,\psi_k(i),
\qquad
\mu_a\eqdef\!\!\sum_{i:f(i)=a}\!\!\pi_i=P(X{=}a),
\label{eq:pushforward}
\end{equation}
so that, the $k=1$ mode giving the product marginal $\mu_a\mu_b$,
\begin{equation}
p_d(a,b)\eqdef P(X_0{=}a,X_d{=}b)
=\mu_a\mu_b+\sum_{k\ge2}\lambda_k^{d}\,\phi_k(a)\phi_k(b).
\label{eq:obsjoint}
\end{equation}
This is a perturbation $p_d(a,b)=\mu_a\mu_b(1+\tilde\epsilon_{ab})$ of the
product marginal with
\[
\tilde\epsilon_{ab}=\sum_{k\ge2}\lambda_k^{d}\phi_k(a)\phi_k(b)/(\mu_a\mu_b),
\]
of exactly the form \eqref{eq:eps} that drives the $\chi^2$ expansion. Its
row and column sums vanish, $\sum_a\phi_k(a)=\langle\psi_k,\psi_1\rangle_\pi=0$
for $k\ge2$, so the linear term drops as in \eqref{eq:squarelaw} and
\begin{align}
\ln2&\cdot\I(X_0;X_d)=\tfrac12\,\tilde\chi^2(1+o(1))\label{eq:obschi}\\
&
\tilde\chi^2=\sum_{a,b}\frac{\bigl(\sum_{k\ge2}\lambda_k^{d}\phi_k(a)\phi_k(b)\bigr)^2}{\mu_a\mu_b}.\nonumber
\end{align}
The $k=l=2$ term dominates because $|\lambda_3|<|\lambda_2|$, giving
$\tilde\chi^2=\lambda_2^{2d}\bigl(\sum_a\phi_2(a)^2/\mu_a\bigr)^2(1+o(1))$,
and hence
\begin{equation}
\I(X_0;X_d)=\frac{|\lambda_2|^{2d}}{2\ln2}\,
\bigl\|\Pi_f\psi_2\bigr\|_{L^2(\pi)}^{4}\,(1+o(1)),
\label{eq:hmmlower}
\end{equation}
where $\Pi_f$ denotes the conditional expectation (orthogonal projection in
$L^2(\pi)$) onto the subspace of $f$-measurable functions. Indeed
$\phi_2(a)/\mu_a=\mathbb E_\pi[\psi_2(S)\mid f(S){=}a]$, so
\[
\sum_a\frac{\phi_2(a)^2}{\mu_a}
=\bigl\|\mathbb E_\pi[\psi_2\mid f(S)]\bigr\|_{L^2(\pi)}^2
=\|\Pi_f\psi_2\|^2 .
\]
The constant in \eqref{eq:hmmlower} is strictly positive iff
$\Pi_f\psi_2\neq0$, i.e.\ iff $\psi_2$ is not orthogonal to the
$f$-measurable subspace---which is precisely the statement that $f$ is not
orthogonal to the $\lambda_2$-eigenspace, since
$\langle\psi_2,g\circ f\rangle_\pi=\sum_a g(a)\phi_2(a)$ is nonzero for some
$g$ iff $\phi_2\not\equiv0$. Under that hypothesis
$\I(X_0;X_d)=\Theta(|\lambda_2|^{2d})$, the sandwich \eqref{eq:hmmsandwich}
closes, and $T(d)=\Theta(|\lambda_2|^{2d})$, completing the proof of
Thm.~\ref{thm:hmm}. As a consistency check, a projection contracts,
$\|\Pi_f\psi_2\|\le\|\psi_2\|=1$, so the observed leading constant
$\|\Pi_f\psi_2\|^4\le1$, in agreement with
$\I(X_0;X_d)\le\I(S_0;S_d)\sim|\lambda_2|^{2d}/(2\ln2)$: the emission
attenuates the sub-dominant mode but, unless it annihilates it, leaves the
rate unchanged.

\paragraph{The lower bound of Theorem~\ref{thm:hmm} without reversibility}
The reduction is not special to the reversible case. For an arbitrary finite
kernel one repeats \eqref{eq:pushforward}--\eqref{eq:obschi} with the
rank-one leading term of $Q^{d}=(P-\Pi_1)^{d}$ from
Appendix~\ref{app:nonrev}: with right/left sub-dominant eigenvectors
$Qr_2=\lambda_2 r_2$, $\ell_2 Q=\lambda_2\ell_2$, normalized $\ell_2 r_2=1$,
one has $(Q^{d})_{ij}=\lambda_2^{d}(r_2)_i(\ell_2)_j+o(|\lambda_2|^{d})$ for real
simple $\lambda_2$ with $|\lambda_3|<|\lambda_2|$, so with
$u_a=\sum_{f(i)=a}\pi_i(r_2)_i$ and $v_b=\sum_{f(j)=b}(\ell_2)_j$,
\[
\I(X_0;X_d)=\frac{|\lambda_2|^{2d}}{2\ln2}
\Bigl(\sum_a\frac{u_a^2}{\mu_a}\Bigr)\Bigl(\sum_b\frac{v_b^2}{\mu_b}\Bigr)(1+o(1)),
\]
positive iff $f$ preserves both the left and the right sub-dominant modes;
reversibility ($\ell_2=\pi\odot r_2$, $\psi_2=r_2$) makes
$u_a=v_a=\phi_2(a)$ and collapses both factors to $\|\Pi_f\psi_2\|^2$,
recovering \eqref{eq:hmmlower}. For a defective $\lambda_2$ only the upper bound
$O(d^{2(m-1)}|\lambda_2|^{2d})$ is claimed (Prop.~\ref{prop:nonrev}).

\paragraph{Proof of the exact spectral measure of the binary chain
(Sec.~\ref{sec:spectral})} The symmetric binary
chain makes the representation exact rather than leading-order. From
\eqref{eq:binary}, $T(d)=1-\Hb\bigl((1-\lambda_2^{d})/2\bigr)$; the entropy
series
$\Hb(\tfrac12-x)=1-\tfrac1{2\ln2}\sum_{m\ge1}(2x)^{2m}/\bigl(m(2m-1)\bigr)$
at $2x=\lambda_2^{d}$ gives
\begin{equation}
T(d)=\frac{1}{2\ln2}\sum_{m\ge1}
\frac{\bigl(\lambda_2^{2m}\bigr)^{d}}{m(2m-1)},
\label{eq:binexact}
\end{equation}
an \emph{exact} spectral representation (Def.~\ref{def:spectral}) with atoms
at $\mu_m=\lambda_2^{2m}$ and positive weights
$w_m=\tfrac1{2\ln2}\,[m(2m-1)]^{-1}$. The weights sum to one: the partial
fraction $\tfrac1{m(2m-1)}=\tfrac2{2m-1}-\tfrac1m$ gives
\[
\sum_{m\ge1}\frac1{m(2m-1)}
=2\sum_{m\ge1}\Bigl(\frac1{2m-1}-\frac1{2m}\Bigr)=2\ln2,
\]
so $\sum_{m\ge1}w_m=1$. The atoms $\mu_m=\lambda_2^{2m}$ are geometric in
$m$ and accumulate at $\mu=0$, leaving the top atom $\mu_1=\lambda_2^2<1$
isolated from the edge $\mu=1$; by Thm.~\ref{thm:spectral} the chain
therefore decays geometrically at rate $\lambda_2^2$---an exact instance of
the spectral-gap criterion. The leading atom $m=1$ recovers
\eqref{eq:pointmass}.
\hfill$\blacksquare$

\section{Proof of Proposition~\ref{prop:nonrev}: the square law for
non-reversible kernels}
\label{app:nonrev}

We prove Prop.~\ref{prop:nonrev} for an arbitrary irreducible, aperiodic
finite kernel $P$, reversible or not. The
reversible computation of Appendix~\ref{app:gapped} used three facts---real
eigenvalues, a $\pi$-orthonormal eigenbasis, and the resulting clean sum
$\chi^2=\sum_{k\ge2}\lambda_k^{2d}$---none of which survives in general. What
the square law actually needs is only that (i) the first-order term of the
log-expansion vanishes and (ii) $\chi^2$ is comparable to
$\|P^{d}-\Pi_1\|^2$; both hold with no reversibility.

\emph{Perron projector.} Let $P$ be stochastic, irreducible, and aperiodic
on a finite state space, with stationary law $\pi>0$ (all entries positive).
Perron--Frobenius gives a simple $\lambda_1=1$ and $|\lambda_k|<1$ for
$k\ge2$, ordered $1>|\lambda_2|\ge|\lambda_3|\ge\cdots$. Let
$\Pi_1=\mathbf1\pi$ be the rank-one stationary projector,
$(\Pi_1)_{ij}=\pi_j$. Since $P\mathbf1=\mathbf1$ and $\pi P=\pi$, one has
$P\Pi_1=\Pi_1 P=\Pi_1$ and $\Pi_1^2=\Pi_1$, so with $Q\eqdef P-\Pi_1$,
\[
Q^{d}=P^{d}-\Pi_1,\quad
\operatorname{spec}(Q)=\{0\}\cup\{\lambda_k\}_{k\ge2},\quad
\rho(Q)=|\lambda_2|.
\]
Write the joint law of $(X_0,X_d)$ as a perturbation of the product,
\[
p_d(i,j)=\pi_i P^{d}_{ij}=\pi_i\pi_j(1+\epsilon_{ij}),\qquad
\epsilon_{ij}=\frac{(Q^{d})_{ij}}{\pi_j},
\]
which is real even when the modes of $Q$ are complex.

\emph{Step 1: the linear term vanishes.} In the reversible proof this was
read off eigenfunction orthogonality; in general it follows from
stochasticity and stationarity alone. Summing
$p_d(i,j)=\pi_i\pi_j(1+\epsilon_{ij})$ over $j$ and using
$\sum_j P^{d}_{ij}=1$ gives $\sum_j\pi_j\epsilon_{ij}=0$ for every $i$;
summing over $i$ and using $\pi P^{d}=\pi$ gives $\sum_i\pi_i\epsilon_{ij}=0$
for every $j$.

\emph{Step 2: second-order expansion.} 
With $\max_{ij}|\epsilon_{ij}|
=O(d^{m-1}|\lambda_2|^d)\to0$,
the expansion
$(1+\epsilon)\ln(1+\epsilon)=\epsilon+\tfrac12\epsilon^2\bigl(1+O(\epsilon)\bigr)$
is uniform, and in
$\ln2\cdot\I(X_0;X_d)=\sum_{ij}\pi_i\pi_j(1+\epsilon_{ij})\ln(1+\epsilon_{ij})$
the linear part $\sum_{ij}\pi_i\pi_j\epsilon_{ij}=0$ by Step 1,
while the cubic remainder is
$O(d^{m-1}|\lambda_2|^d)\,\chi^2$.
Hence
\begin{align*}
\ln 2\cdot\I(X_0;X_d)&=\tfrac12\chi^2\bigl(1+O(d^{m-1}|\lambda_2|^d)\bigr),\\
\chi^2&=\textstyle\sum_{ij}\pi_i\pi_j\epsilon_{ij}^2 .
\end{align*}
(Orthonormality would now collapse $\chi^2$ to $\sum_{k\ge2}\lambda_k^{2d}$;
that collapse is the only step needing reversibility, and we do not use it.)

\emph{Step 3: $\chi^2$ is a weighted matrix norm.} Substituting
$\epsilon_{ij}=(Q^{d})_{ij}/\pi_j$,
\[
\chi^2=\sum_{ij}\frac{\pi_i}{\pi_j}\,(Q^{d})_{ij}^2,\qquad
c_1\|Q^{d}\|_F^2\le\chi^2\le c_2\|Q^{d}\|_F^2,
\]
with $c_1=\pi_{\min}/\pi_{\max}$ and $c_2=\pi_{\max}/\pi_{\min}$ positive
constants (finite state space, $\pi>0$).

\emph{Step 4: two-sided bound on $\|Q^{d}\|$.} Put $Q$ in Jordan form. A
block $\lambda_kI+N$ of size $m_k$ has
$J_k^{d}=\sum_{p<m_k}\binom{d}{p}\lambda_k^{d-p}N^{p}$, so
$\|J_k^{d}\|=O(d^{m_k-1}|\lambda_k|^{d})$; the dominant block, at modulus
$|\lambda_2|$ and largest size $m$, gives
$\|Q^{d}\|_F=O(d^{m-1}|\lambda_2|^{d})$. 
For the lower bound, take a nonzero right eigenvector $r_2$
with $Qr_2=\lambda_2r_2$. Then
\[
\|Q^d\|_F\ge \|Q^d\|_{\mathrm{op}}
\ge \frac{\|Q^d r_2\|_2}{\|r_2\|_2}
=|\lambda_2|^d.
\]

A complex $\lambda_2$ does not affect these two-sided bounds, since only
$|\lambda_2^{d}|=|\lambda_2|^{d}$ enters, although it can make the leading
term of $\chi^2$ oscillate in $d$. The lower bound uses only an eigenvector,
so for a defective block we claim the factor $d^{m-1}$ in the upper bound
only.

\emph{Conclusion.} Combining Steps 2--4,
\[
\I(X_0;X_d)=\frac{\chi^2}{2\ln2}\bigl(1+o(1)\bigr),
\]
\[
c|\lambda_2|^{2d}\le\I(X_0;X_d)\le Cd^{2(m-1)}|\lambda_2|^{2d},
\]
with $m$ the largest Jordan block at radius $|\lambda_2|$, so
$\I(X_0;X_d)=\Theta(|\lambda_2|^{2d})$ for $m=1$.
The doubling comes solely from the linear term dropping (Step 1), a
stochasticity--stationarity fact; reversibility was used in
Appendix~\ref{app:gapped} only to name the constant. Applying this to the
state chain of an order-$r$ source and, through the data-processing chain
$X_{-\infty}^{t-d}-S_{t-d}-S_t-X_t$, to a hidden Markov source recovers
$T(d)=\Theta(|\lambda_2|^{2d})$ of Prop.~\ref{prop:markov} and
Thm.~\ref{thm:hmm}, with Assumption~\ref{ass:spec} for the matching lower
bound.
\hfill$\blacksquare$

\section{Proof of Proposition~\ref{prop:echo}}
\label{app:prop9}

Throughout, $D\ge1$, $q\in(0,1)$, and the noisy echo is
\begin{equation}
X_t = X_{t-D}\oplus N_t,\qquad t>D,
\label{eq:F-echo}
\end{equation}
where the seeds $X_1,\dots,X_D$ are \emph{i.i.d.}\ uniform on $\{0,1\}$, the noise
variables $N_t$, $t>D$, are i.i.d.\ $\mathrm{Bernoulli}(q)$, and the seeds and the noise are mutually independent. We write
$H_{\mathrm b}$ for the binary entropy and, for $k\ge1$,
\begin{equation}
p_k \triangleq \tfrac12\big(1-(1-2q)^k\big),
\label{eq:F-pk}
\end{equation}
so that \eqref{eq:Techo} reads $T(d)=1-H_{\mathrm b}(p_{\lceil d/D\rceil})$. The proof has five steps:
(A)~stationarity, ergodicity and regularity; (B)~decomposition into $D$ independent residue
chains; (C)~reduction to the residue class of $t$; (D)~reduction to the most recent visible class
member; (E)~evaluation of the resulting binary symmetric channel.

\subsection{Stationarity, ergodicity and regularity}

Let $S_t\triangleq(X_{t-D+1},\dots,X_t)\in\{0,1\}^D$ be the window of the last $D$ symbols. By
\eqref{eq:F-echo},
\[
S_{t+1}=\big(X_{t-D+2},\dots,X_t,\;X_{t-D+1}\oplus N_{t+1}\big),
\]
and $N_{t+1}$ is independent of $(S_D,\dots,S_t)$, so $\{S_t\}_{t\ge D}$ is a Markov chain on
$\{0,1\}^D$ with kernel
\begin{align*}
P(s,s')&=\mathbb 1\{s'_{1:D-1}=s_{2:D}\}\\
&\quad\times q^{\,s_1\oplus s'_D}(1-q)^{1-(s_1\oplus s'_D)} .
\end{align*}

\emph{Doubly stochastic.} A target $s'$ has exactly two predecessors, $s=(x,s'_1,\dots,s'_{D-1})$
with $x\in\{0,1\}$, and their weights are $q$ and $1-q$ in some order. Hence
$\sum_s P(s,s')=1$, and the uniform law $u$ on $\{0,1\}^D$ is stationary.

\emph{Stationarity of $\{X_t\}$.} The seeds being i.i.d.\ uniform means exactly that $S_D\sim u$.
The chain therefore starts in its stationary law, so $\{S_t\}_{t\ge D}$, and with it
$\{X_t\}_{t\ge1}$, is stationary. By the Kolmogorov extension theorem it extends to a stationary
process $\{X_t\}_{t\in\mathbb Z}$ satisfying \eqref{eq:F-echo} for all $t$, with each $N_t$
independent of $X_{-\infty}^{t-1}$; this two-sided version is the one used in $T(d)$.

\emph{Irreducible and aperiodic.} Since $q\in(0,1)$, each new symbol takes either value with
positive probability, so from any state $s$ the chain reaches any state $s'$ in exactly $D$
steps (writing the $D$ bits of $s'$ one at a time), and also in exactly $D+1$ steps. Hence the
kernel is irreducible and aperiodic.

A stationary, irreducible, aperiodic finite-state Markov chain is mixing, hence ergodic and
strongly mixing; so is $\{X_t\}$, a coordinate of $\{S_t\}$. By Sec.~\ref{sec:prelim}, strong mixing implies
regularity. Every marginal of $u$ is uniform, so $H(X_t)=1$.

\emph{Role of the assumptions.} If the seeds were only marginally uniform but dependent, then
$S_D\not\sim u$ and the process need not be stationary; Step~(B) below would also fail. If
$q\in\{0,1\}$ the chain is periodic and deterministic, $T(d)\equiv1$, and the process is not
regular ($T(\infty)\neq0$). If $q=\tfrac12$ then $T\equiv0$. Values $q>\tfrac12$ are allowed,
since $H_{\mathrm b}$ is symmetric about $\tfrac12$.

\subsection{Residue decomposition}

For $r\in\{0,1,\dots,D-1\}$ define the residue chain $Y^{(r)}_k\triangleq X_{r+kD}$,
$k\in\mathbb Z$. By \eqref{eq:F-echo},
\[
Y^{(r)}_k=Y^{(r)}_{k-1}\oplus N_{r+kD}.
\]

\emph{Lemma F.1.} The processes $Y^{(0)},\dots,Y^{(D-1)}$ are independent, and each is a
stationary binary symmetric Markov chain with flip probability $q$ and uniform marginals.

\emph{Proof.} Consider first the one-sided process. For $t\ge1$, $Y^{(r)}$ is a function of its
seed $X_{r'}$ (the unique $r'\in\{1,\dots,D\}$ with $r'\equiv r\bmod D$) and of its own noise
$\{N_{r'+kD}\}_{k\ge1}$. These index sets are disjoint across $r$, and all seeds and noise
variables are mutually independent, so the $D$ residue chains are independent. Each starts from a
uniform seed and flips independently with probability $q$ at every step. Uniform input to a
binary symmetric channel gives uniform output, so each chain stays uniform and is stationary.
Finite-dimensional distributions determine the law of the two-sided extension, so independence
and stationarity carry over to $k\in\mathbb Z$. \hfill$\blacksquare$

\begin{figure}[t]
\centering
\includegraphics[width=0.6\textwidth]{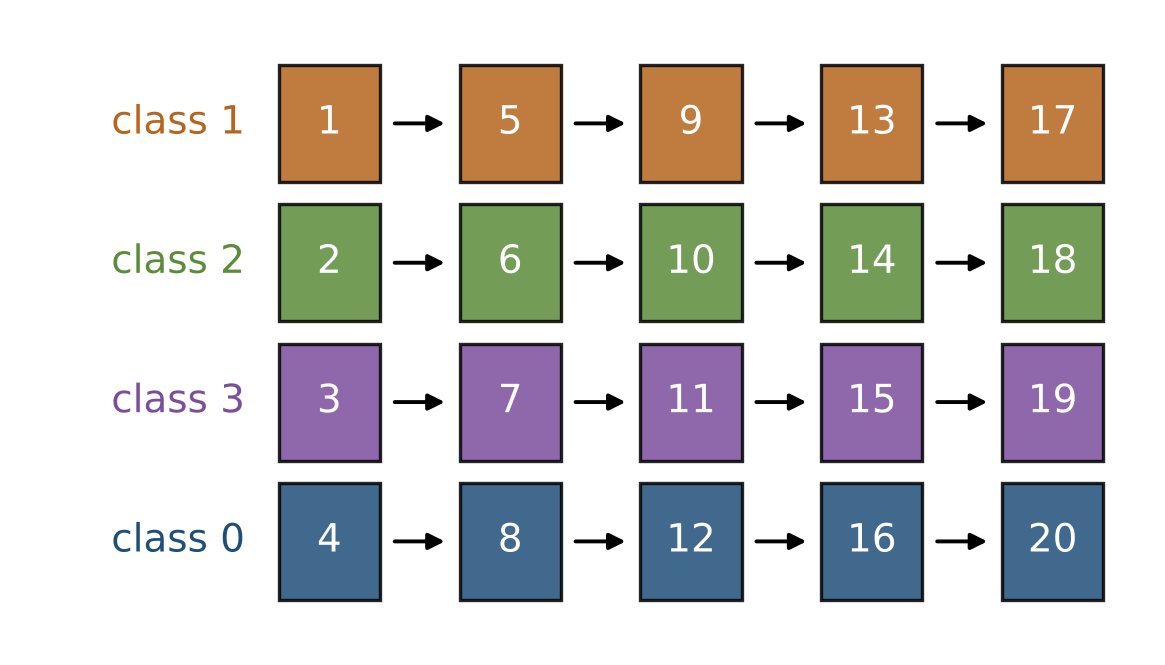}
\caption{Residue decomposition of the echo of Fig.~\ref{fig:echoproc}
($D=4$): the symbols split into $D$ independent binary symmetric chains, one
per residue class mod $D$ (Lemma~F.1).}
\label{fig:residues}
\end{figure}

The two-point information follows at once. If $D\nmid d$, then $X_t$ and $X_{t-d}$ lie in
different residue classes, so $\mathrm I(X_t;X_{t-d})=0$. If $d=kD$, then
$\mathrm I(X_t;X_{t-d})=1-H_{\mathrm b}(p_k)$ by Step~(E). This is the claim in Sec.~\ref{sec:apps} that only
the full-past $T(d)$ sees the plateau.

\subsection{Reduction to the residue class of $t$}

Fix $t$ and $d\ge1$, and split the conditioning past $X_{-\infty}^{t-d}$ into
\[
C\triangleq\{X_{t-kD}:\ k\ge1,\ t-kD\le t-d\},\qquad O\triangleq X_{-\infty}^{t-d}\setminus C,
\]
the members of $t$'s residue class and everything else. By Lemma~F.1, $(X_t,C)$ is a function of
$t$'s residue chain and $O$ of the other $D-1$ chains, so $(X_t,C)\perp O$. Hence
$\mathrm I(X_t;O\mid C)=0$, and the chain rule gives
\begin{equation}
T(d)=\mathrm I(X_t;C,O)=\mathrm I(X_t;C)+\mathrm I(X_t;O\mid C)=\mathrm I(X_t;C).
\label{eq:F-ownclass}
\end{equation}

\subsection{Reduction to the most recent visible class member}

\emph{Which class members are visible.} A member $X_{t-kD}$ belongs to $C$ iff
\[
t-kD\le t-d\iff kD\ge d\iff k\ge\lceil d/D\rceil\triangleq k^\star .
\]
Thus $C=\{X_{t-k^\star D},X_{t-(k^\star+1)D},\dots\}$, and $X_{t-k^\star D}$ is the most recent
visible member. For example, with $D=4$, $t=20$, $d=6$, the visible times are $\le14$; the class
of $t$ is $\{\dots,8,12,16,20\}$; $X_{16}$ is hidden, $k^\star=\lceil6/4\rceil=2$, and the most
recent visible member is $X_{12}=X_{t-2D}$.

\emph{Only the most recent member matters.} Unrolling the residue chain forward from that member,
\begin{equation}
X_t=X_{t-k^\star D}\oplus Z,\qquad Z\triangleq\bigoplus_{j=0}^{k^\star-1}N_{t-jD}.
\label{eq:F-unroll}
\end{equation}
The noise variables in $Z$ occur at times $t-(k^\star-1)D,\dots,t$, all later than
$t-k^\star D$. They are therefore independent of $X_{t-k^\star D}$ and of every older member of
$C$, which are functions of noise at earlier times and of the class's initial value. Given
$X_{t-k^\star D}$, the only uncertainty left in $X_t$ is $Z$, on which the older members carry no
information. Formally,
\begin{align*}
&\mathrm I\big(X_t;\{X_{t-kD}\}_{k>k^\star}\,\big|\,X_{t-k^\star D}\big)\\
&\qquad=\mathrm I\big(Z;\{X_{t-kD}\}_{k>k^\star}\,\big|\,X_{t-k^\star D}\big)=0,
\end{align*}
and with \eqref{eq:F-ownclass} the chain rule gives
\begin{equation}
T(d)=\mathrm I(X_t;C)=\mathrm I\big(X_t;X_{t-k^\star D}\big).
\label{eq:F-newest}
\end{equation}
This is the Markov property of the residue chain: the most recent witness screens off the older
ones.

\subsection{Evaluation: a cascade of binary symmetric channels}

By \eqref{eq:F-unroll}, $X_{t-k^\star D}\mapsto X_t$ is a binary symmetric channel whose
crossover is $P(Z=1)$, with $Z$ independent of the input. Since $Z$ is a sum modulo 2 of $k^\star$
i.i.d.\ $\mathrm{Bernoulli}(q)$ variables,
\begin{align*}
1-2P(Z=1)&=\mathbb E\big[(-1)^Z\big]\\
&=\prod_{j=0}^{k^\star-1}\mathbb E\big[(-1)^{N_{t-jD}}\big]=(1-2q)^{k^\star},
\end{align*}
so $P(Z=1)=p_{k^\star}$ of \eqref{eq:F-pk}: $X_t\ne X_{t-k^\star D}$ iff an odd number of the
$k^\star$ flips occur. For example, $p_1=q$ and $p_2=q(1-q)+(1-q)q=2q(1-q)$, since two flips cancel.
With the uniform input of Step~(A),
\begin{align*}
\mathrm I\big(X_t;X_{t-k^\star D}\big)&=H(X_t)-H\big(X_t\mid X_{t-k^\star D}\big)\\
&=1-H_{\mathrm b}\big(p_{k^\star}\big).
\end{align*}
Combining with \eqref{eq:F-newest} and $k^\star=\lceil d/D\rceil$ yields \eqref{eq:Techo}. \hfill$\blacksquare$

\subsection{Shape of the staircase}

The map $k\mapsto 1-H_{\mathrm b}(p_k)$ is strictly decreasing to $0$: $|1-2q|<1$ makes
$|1-2p_k|=|1-2q|^k$ strictly decreasing to $0$, and $1-H_{\mathrm b}(\tfrac12(1-x))$ is strictly
increasing in $|x|$ and vanishes at $x=0$. Since $\lceil d/D\rceil$ is constant on each block
$(jD,(j+1)D]$, $T(d)$ is
\begin{itemize}
\item flat at $1-H_{\mathrm b}(q)$ for $1\le d\le D$ (the parent $X_{t-D}$ is visible);
\item constant on each block $jD<d\le(j+1)D$, at the value $1-H_{\mathrm b}(p_{j+1})$ given by
$j+1$ hops;
\item strictly lower at $d=jD+1$ than at $d=jD$, and $T(d)\to0$ as $d\to\infty$.
\end{itemize}
This agrees with Proposition~\ref{prop:decay}. $T$ is non-increasing; $T(1)=1-H_{\mathrm b}(q)=H(X_t)-\bar H$,
since the entropy rate is $\bar H=H(X_t\mid X_{-\infty}^{t-1})=H(X_t\mid X_{t-D})=H_{\mathrm b}(q)$
(the case $d=1$ of \eqref{eq:F-newest}); and $T(\infty)=0$, as regularity requires. For the
experiment of Sec.~\ref{sec:apps} ($D=40$, $q=0.1$), the first two stairs are $1-H_{\mathrm b}(0.1)\approx0.53$
bits for $d\le40$ and $1-H_{\mathrm b}(0.18)\approx0.32$ bits for $41\le d\le80$.

Information in the echo therefore ages in hops, not in clock time. Hiding the most recent $d-1$
symbols costs nothing while the hidden symbols belong to other residue classes, which carry no
information about $X_t$, and costs one hop each time $d$ passes a multiple of $D$.

\end{document}